\documentclass[11pt]{article}
\usepackage{amsmath,amsthm,fullpage,amsfonts,amssymb}
\allowdisplaybreaks
\usepackage{hyperref}
\usepackage[capitalize]{cleveref}
\usepackage{mathtools,microtype}
\usepackage{enumitem}
\usepackage{multirow,caption,booktabs,cases}
\usepackage[dvipsnames,table,xcdraw]{xcolor}
\hypersetup{colorlinks=true,linkcolor=Periwinkle,citecolor=Periwinkle,urlcolor=cyan}
\usepackage{pgfplots}
\pgfplotsset{compat=1.17}
\usepackage{algorithm}
\usepackage{thmtools}
\usepackage[noend]{algpseudocode}
\usepackage[style=alphabetic,maxbibnames=99,minalphanames=3,maxalphanames=6,backref=true]{biblatex}

\DefineBibliographyStrings{english}{
  backrefpage  = {cited on p.},
  backrefpages = {cited on pp.},
}

\newtheorem{theorem}{Theorem}[section]
\newtheorem{lemma}[theorem]{Lemma}
\newtheorem{definition}[theorem]{Definition}
\newtheorem{claim}[theorem]{Claim}
\crefname{claim}{Claim}{Claims}
\crefname{equation}{}{}
\crefname{figure}{Figure}{Figures}
\Crefname{figure}{Figure}{Figures}
\renewcommand{\epsilon}{\eps}
\renewcommand{\phi}{\varphi}
\newcommand{\paren}[1]{{\left( {#1} \right)}}
\newcommand{\set}[1]{{\left\{ {#1} \right\}}}
\newcommand{\E}{\mathbb{E}}
\newcommand{\N}{\mathbb{N}}
\newcommand{\R}{\mathbb{R}}
\newcommand{\cA}{\mathcal{A}}
\newcommand{\cB}{\mathcal{B}}
\newcommand{\cM}{\mathcal{M}}
\newcommand{\cN}{\mathcal{N}}
\newcommand{\cT}{\mathcal{T}}
\newcommand{\cU}{\mathcal{U}}
\newcommand{\cW}{\mathcal{W}}
\newcommand{\cX}{\mathcal{X}}
\newcommand{\cY}{\mathcal{Y}}
\newcommand{\cZ}{\mathcal{Z}}
\newcommand{\wt}[1]{\widetilde{#1}}
\newcommand{\Lap}{\mathrm{Lap}}
\newcommand{\linf}{\ell_\infty}
\newcommand{\eps}{\varepsilon}
\newcommand{\del}{\delta}
\newcommand{\simed}{\approx_{\eps,\delta}}
\def\polylog{\operatorname{polylog}}
\newcommand{\inn}[1]{\left\langle #1 \right\rangle}

\newcommand{\commentstyle}[1]{{\footnotesize \textcolor{CadetBlue}{#1}}}
\newcommand{\hmq}{\mathsf{HMQ}}
\DeclareMathOperator{\poly}{poly}
\DeclareMathOperator{\Var}{Var}
\newcommand{\Ot}{\widetilde{O}}
\newcommand{\tri}{\mathsf{tri}}
\newcommand{\tA}{\tilde{A}}
\newcommand{\Lh}{\hat{L}}
\newcommand{\clip}{\mathrm{clip}}
\newcommand{\norm}[1]{\lVert #1 \rVert}
\newcommand{\treemech}{\mathsf{Count}}
\newcommand{\cedp}{c_{\eps, \del}}
\newcommand{\TriCount}{\mathsf{TriCount}}
\newcommand{\codeg}{\mathrm{codeg}}
\newcommand{\mechadj}{\cM_{\mathrm{adj}}}
\newcommand{\cdp}{c_{\mathrm{dp}}}
\newcommand{\dstream}{\vec{x}}
\newcommand{\answer}{\vec{y}}
\newcommand{\coarseA}{{\bar A}}
\newcommand{\wedgeoutputbd}{\mu}
\newcommand{\wedgeerr}{\gamma}
\newcommand{\wedgesimple}{\cW_{\mathrm{simple}}}
\newcommand{\wedgebetter}{\cW_{\mathrm{hard}}}

\definecolor{ourworkgreen}{RGB}{225,242,225}

\title{Optimal Edge-Differentially Private Triangle Counting in \\ Fully Dynamic Graph Streams}
\author{
    \normalsize Sofya Raskhodnikova\thanks{Boston University,
    \texttt{\{sofya,wagaman,zavyalov\}@bu.edu.}}
    \and \normalsize Satchit Sivakumar\thanks{Harvard University,
    \href{run:}{\textcolor{black}{\texttt{satchit\_sivakumar@seas.harvard.edu}}}.}
    \and \normalsize Connor Wagaman\footnotemark[1]
    \and \normalsize Anatoly Zavyalov\footnotemark[1]
}
\date{\normalsize December 15, 2026 \\ }

\begin{document}
\maketitle

\begin{abstract}

We study triangle counting in \emph{fully dynamic} graph streams with \emph{edge-differential privacy}.
In this setting, the input is a stream of $T$ edge insertions and deletions on $n$ vertices,
and the algorithm must output an estimate of the current number of triangles at every time step.
We investigate both event-level and item-level edge privacy guarantees, where the former protects a single update to an edge and the latter protects all updates to an edge.
Prior work, in particular of Raskhodnikova and Steiner (PODS 2025), provided bounds on the additive error that are tight in only some parameter regimes, and
{it was unknown whether event-level privacy permits smaller error than item-level privacy in all regimes.}
This question is part of a broader challenge that has emerged in the continual release model of differential privacy: for many fundamental problems, it is unclear how to exploit less restrictive event-level privacy guarantees to achieve better accuracy.

We completely resolve the error required for triangle counting in both the event-level and item-level settings (up to polylog factors in $n$ and $T$). In the process, we develop
new algorithmic and lower bound
techniques.

On the algorithmic side, we build significantly on the standard continual release
algorithm of differentially private recomputation at periodic
checkpoints.
For event-level privacy, {we introduce a new \emph{checkpoint-and-interpolate} framework}. Rather than just outputting the previously computed value between checkpoints, it uses private estimates of adjacency matrices to track changes in the triangle count between checkpoints.
This reduces the error in the outputs between checkpoints,
allowing for less frequent recomputation.
To further refine our estimate, a key idea is that a main source of error can be reduced using a subtler private estimate of the length-two walk matrix.
For item-level privacy, we construct proxy functions for the
triangle count that trade off approximation error for lower
sensitivity,
reducing the overall error at recomputation
checkpoints.

Our event-level lower bounds rely on a new reconstruction attack
that simplifies and generalizes existing attacks based on
outer-product queries.
It accommodates rectangular
rather than just square data and query matrices, making it more
flexible to use in reductions. It also uses fixed rather than
random query matrices, significantly simplifying the analysis
of the attack.

\end{abstract}

{
    \newpage
    \hypersetup{linkcolor=black}
    \setcounter{tocdepth}{2}
    \tableofcontents
    \newpage
}

    \newpage

\section{Introduction}

Many databases containing sensitive information evolve over time. Facebook friendships are formed and dissolved, communication networks change, and medical records are updated. Aggregate information about these databases is valuable, but tracking it over time requires repeated releases that may expose information about the same individuals. Indeed,
releasing many accurate aggregate statistics about a database can reveal nearly all of its entries \cite{DinurN03,dwork2017exposed}.

The widely used framework of differential privacy (DP) \cite{DworkMNS16} simultaneously enables accurate releases of aggregate information about a database and protection of its sensitive content. Specifically, DP requires the algorithm producing these releases to have similar output distributions on every pair of \emph{neighboring} databases---that is, inputs that differ in one record---which, intuitively, protects the privacy of any single record. While DP was initially formulated for static tabular databases, the framework has been adapted to other settings by modifying the notion of neighboring inputs.
The \emph{continual release} (a.k.a.\ \emph{continual observation}) model \cite{DworkNPR10,ChanSS11} adapts DP to a dynamic setting, where the database is updated and refreshed output is released at each time step. The privacy guarantee must hold for the entire sequence of outputs on neighboring update streams. A growing literature investigates graph statistics in this model under \emph{edge DP} \cite{FichtenbergerHO21,JainSW24,EpastoLMZ24,RaskhodnikovaS25,AnderssonJS26}, where neighboring streams differ only in updates to a single edge.
Following \cite{FichtenbergerHO21,RaskhodnikovaS25}, we study the \emph{fully dynamic} setting, where edges can be both inserted and deleted.

We develop new algorithmic and lower-bound techniques for continual
release through the study of \emph{triangle counting} in fully dynamic streams.
The triangle count of a graph is the number of triples of vertices
that form a clique. It is a fundamental statistic in network analysis that also captures the intrinsic difficulty of privately releasing fully dynamic graph data.
Triangle counts are basic ingredients of clustering measures
\cite{TsourakakisKMF09} and have been used
to study the formation of social ties
\cite{holland1970method,kossinets2006empirical,leskovec2008microscopic},
small-world networks \cite{watts1998collective}, and contact patterns
relevant to disease spread \cite{toth2015heterogeneity}.
Triangle counting also illustrates the challenges of private continual
release: a single edge can belong to many triangles, and updates to
other edges can repeatedly change its contribution to the count.

\paragraph{Problem formulation.}
We study the additive error required by edge-DP algorithms for triangle counting in fully dynamic graph streams under continual observation.
An algorithm in this setting starts with an empty graph on $n$ vertices, and at each of $T$ time steps processes a single edge insertion or deletion (or no-op) and outputs an updated estimate of the triangle count.
Since a single edge may be updated many times in this setting, two natural levels of privacy protection arise: \emph{event level} and \emph{item level}. Under \emph{event-level} privacy, one neighboring stream can be obtained from the other by replacing one update, or two consecutive updates to the same edge, with no-ops.\footnote{Updates to an edge are consecutive if no intervening update involves that edge. Allowing two updates to be replaced is necessary because replacing just one may produce an invalid graph sequence.} Under \emph{item-level} privacy, neighboring streams may differ in the entire history of updates to one edge.
We investigate
the worst-case $\linf$ error of the outputs (i.e., the maximum additive error over all time steps), achievable with probability at least
$0.9$
over the randomness of the algorithm.

\begin{table*}[t]
\centering
\renewcommand{\arraystretch}{1.3}
\begin{tabular}{|c|l|l|l|c|}
\hline
\textbf{Privacy} & \textbf{Bound}
& \textbf{\cite{RaskhodnikovaS25}}
& \textbf{This work}
&
\\
\hline
\hline
\multirow{2}{*}{\shortstack{{\bf Event-}\\{\bf level}}}
& Upper
& $\Ot(\min\{T,\sqrt{Tn},T^{1/3}n,n^3\})$
& \cellcolor{ourworkgreen}
  $\Ot(\min\{T,T^{3/8}n^{5/8},T^{1/4}n,n^2\})$
& Thm.~\ref{thm:event-level-ub}\\
\cline{2-5}

& Lower
& $\Omega(\min\{T,T^{1/3}n^{2/3},n^2\})$
& \cellcolor{ourworkgreen}
  $\Omega(\min\{T,T^{3/8}n^{5/8},T^{1/4}n,n^2\})$
& Thm.~\ref{thm:lower}\\
\hline
\hline

\multirow{2}{*}{\shortstack{{\bf Item-}\\{\bf level}}}
& Upper
& $\Ot(\min\{T^{4/3},T^{1/3}n,n^3\})$
& \cellcolor{ourworkgreen}
  $\Ot(\min\{T^{7/6},T^{1/3}n,n^3\})$
& Thm.~\ref{thm:upper-item}\\
\cline{2-5}

& Lower
& $\widetilde{\Omega}(\min\{T^{7/6},T^{1/3}n,n^3\})$
& ---
& ---\\
\hline
\end{tabular}

\caption{Additive error of continual triangle counting
in fully dynamic streams of length $T$ on $n$ vertices under
$(\eps,\delta)$-edge-DP, for constant $\eps$ and positive
$\delta=O(1/\poly(T))$.
The notation $\widetilde{O}$ and $\widetilde{\Omega}$ suppresses
$\polylog(n,T)$ factors.
Our bounds are tight up to polylogarithmic factors in all settings.}
\label{tab:results}
\end{table*}

\paragraph{Our contributions.} We establish asymptotically optimal bounds (up to polylogarithmic factors) on the error for triangle counting under both event-level and item-level edge privacy. Although event-level privacy is a weaker requirement than item-level, it was not
previously clear how to take full advantage of this relaxation
algorithmically.
To prove our results, we develop
new algorithmic and lower-bound techniques.
On the algorithmic side, we significantly expand the toolkit for continual release.
For event-level privacy, we introduce a new framework called
\emph{checkpoint-and-interpolate}. It builds on the standard approach of privately estimating the function value at periodic checkpoints and reporting the most recent estimate between checkpoints \cite{JainRSS23,RaskhodnikovaS25}. We correct this estimate by tracking the change in the triangle count between checkpoints. However, tracking this change appears to be just as difficult as tracking the statistic itself at every time step, the very challenge that motivates periodic recomputation. We address this difficulty by using auxiliary statistics of the graph computed at checkpoints to estimate the change indirectly. Specifically, we periodically compute private estimates of functions of the adjacency matrix and length-two-walk matrix to account for triangles that updates between checkpoints create or destroy. We anticipate that periodic recomputation with interpolation will be useful for other continual release problems as well.

Beyond our event-level algorithms, we develop new techniques for both lower bounds and item-level algorithms. For lower bounds, we give a new reconstruction attack that simplifies and generalizes existing attacks based on outer-product queries.
For item-level privacy, we adapt a technique from private triangle
counting in the static setting, constructing lower-sensitivity
proxies that we then
use in place of
triangle counts in periodic recomputation, improving its accuracy.

\subsection{Our Results}

\begin{figure*}[t]
\centering
\begin{tikzpicture}

\begin{axis}[
  name=event,
  width=0.5\linewidth,
  height=0.32\linewidth,
  xmin=1, xmax=5,
  ymin=0.9, ymax=3.1,
  title={Event-level privacy},
  xlabel={$\log_n T$},
  ylabel={$\log_n(\text{error})$},
  xtick={1,2,3,4,5},
  ytick={1,1.5,2,2.5,3},
  legend pos=north west,
  legend cell align=left,
  legend style={font=\scriptsize, draw=none, fill=none},
  grid=major,
  grid style={gray!20},
]
\addplot[thick, blue]
  coordinates {(1,1) (3,1.75) (4,2) (5,2)};
\addlegendentry{this work upper/lower bounds (tight)}

\addplot[thick, dashed, red]
  coordinates {(1,1) (3,2) (5,{8/3})};
\addlegendentry{upper bound of \cite{RaskhodnikovaS25}}

\addplot[thick, dotted, black]
  coordinates {(1,1) (4,2) (5,2)};
\addlegendentry{lower bound of \cite{RaskhodnikovaS25}}
\end{axis}

\begin{axis}[
  at={(event.east)},
  anchor=west,
  xshift=0.08\linewidth,
  width=0.5\linewidth,
  height=0.32\linewidth,
  xmin=0, xmax=1.2,
  ymin=0, ymax=1.5,
  title={Item-level privacy},
  xlabel={$\log_n T$},
  xtick={0,0.5,1,1.2},
  xticklabels={$0$,$1/2$,$1$,$6/5$},
  ytick={0,0.5,1,1.5},
  legend pos=north west,
  legend cell align=left,
  legend style={font=\scriptsize, draw=none, fill=none},
  grid=major,
  grid style={gray!20},
]
\addplot[thick, blue]
  coordinates {(0,0) (1.2,1.4)};
\addlegendentry{this work / prior lower bound}

\addplot[thick, dashed, red]
  coordinates {(0,0) (1,{4/3}) (1.2,1.4)};
\addlegendentry{upper bound of \cite{RaskhodnikovaS25}}
\end{axis}

\end{tikzpicture}

\caption{Error under event-level privacy (left) and item-level privacy
(right) as a function of $\log_n T$, suppressing polylogarithmic factors
and setting $\eps=1$ and $\delta=O(1/\poly(nT))$.
For event-level privacy, shown for $T\in(n,n^5)$, our upper and lower
bounds match up to polylogarithmic factors.
For item-level privacy, we show the regime where our upper bound improves
on that of \cite{RaskhodnikovaS25}; our upper bound matches the prior
lower bound, and the improvement applies for $T\le n^{6/5}$.}
\label{fig:exponents}
\end{figure*}
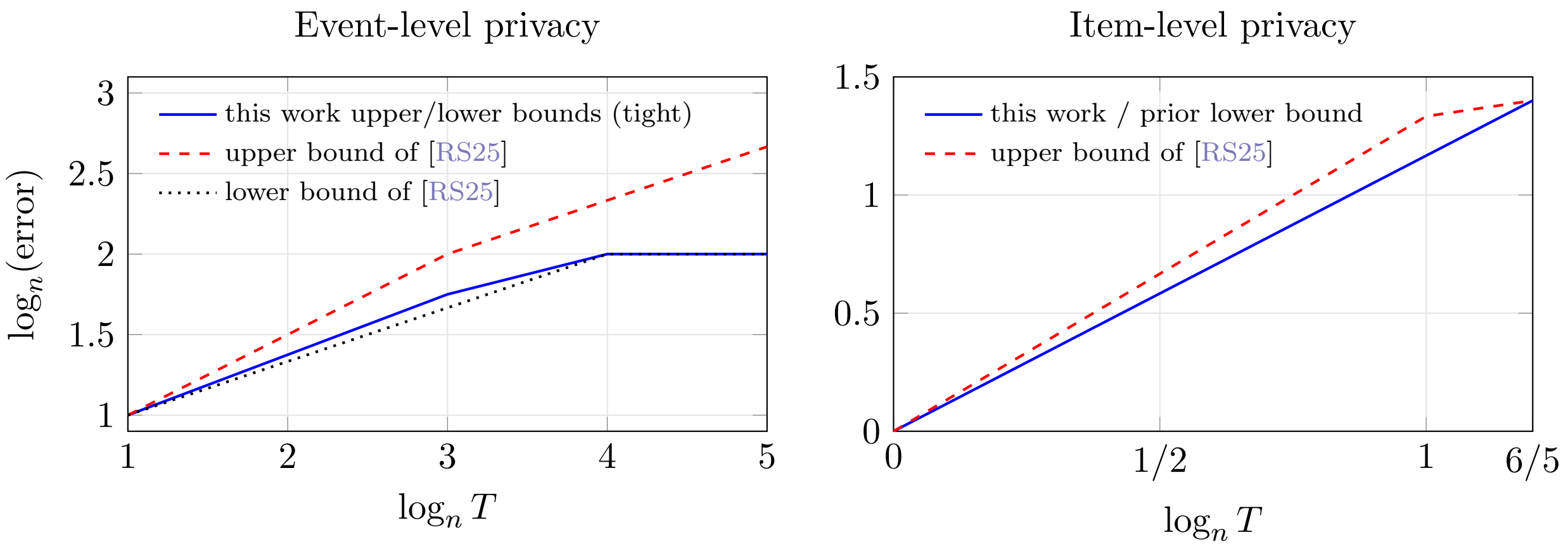

Our results, summarized in \Cref{tab:results} and illustrated in
\Cref{fig:exponents}, characterize the optimal $\ell_\infty$ error
of triangle counting in fully dynamic streams up to polylogarithmic
factors.\footnote{A DP algorithm is called
\emph{pure} if $\delta=0$ and \emph{approximate} if $\delta>0$. We focus on approximate DP.
For item-level privacy, we also resolve the pure-DP case:
\cref{thm:upper-item} gives an algorithm with error
$\Ot(\min\{T^{5/4},T^{1/2}n,n^3\})$,
matching the lower bound of
$\Omega(\min\{T^{5/4},T^{1/2}n,n^3\})$
in \cite{RaskhodnikovaS25} up to polylogarithmic factors.}
We improve both upper and lower bounds for event-level privacy;
for item-level privacy, we match the existing lower bound of
\cite{RaskhodnikovaS25}.
All our algorithms are computationally efficient.

\subsection{Our Techniques}\label{sec:techniques}

\subsubsection{Event-level algorithms}

We develop a new \emph{checkpoint-and-interpolate} framework that builds
on the standard approach of periodic recomputation: privately estimating the function value at
checkpoints and reporting the most recent estimate between them
\cite{ChanSS11,JainRSS23,RaskhodnikovaS25}.
For triangle counting, the standard approach balances noise at checkpoints,
which grows with their number because privacy must hold jointly for
all releases, against changes in the count between checkpoints.
This yields error $\widetilde{O}(T^{1/3}n)$.
Our framework also privately tracks the change since the last
checkpoint and adds it to the stored estimate. This reduces the error
between checkpoints, allowing less frequent recomputation and less noise.

For any quantity that evolves over time, its \emph{increments} are the differences between its values at consecutive time steps. The correction since the last checkpoint is the sum of the triangle-count increments over that interval. A natural tool for privately estimating such running sums is the tree mechanism \cite{DworkNPR10,ChanSS11}, whose error is proportional (up to polylogarithmic factors) to how much the increment sequence can change between neighboring streams. Applied directly to triangle counting, however, it gives poor guarantees: a single edge update can affect the triangles created or destroyed by many subsequent updates, so the triangle-count increments of two event-level neighboring streams may differ at $\Theta(T)$ time steps.

\paragraph{Tracking the change in triangle count through the adjacency matrix.}
Let $A_t$ denote the adjacency matrix at time $t$.
Each increment $A_t-A_{t-1}$ depends only on the current edge update.
Thus, for event-level neighboring streams, at most two increments
differ, each by $\pm1$ in the two symmetric entries representing the
changed edge.\footnote{This does not hold for item-level neighbors,
which may differ in many updates to the same edge.}
The tree mechanism can therefore privately release a noisy adjacency
matrix $\tA_t$ at every time step $t$, with only polylogarithmic
error per entry.

Let $s$ be the most recent checkpoint at or before time $t$, and let
$D_t=A_t-A_s$ be the matrix of edge updates, with entries in
$\{-1,0,1\}$.
For $n\times n$ matrices $B$ and $C$, define
$\tri(B)=\sum_{i<j<k}B_{ij}B_{jk}B_{ik}$ and
$\inn{B,C}=\sum_{i<j}B_{ij}C_{ij}$.
The former is the triangle count when $B$ is an adjacency matrix.
Expanding $\tri(A_t)=\tri(A_s+D_t)$ and grouping the terms according to which matrix contributes each of the three edge factors, we get
\begin{equation}
\label{eq:triangle-checkpoint-expansion}
\tri(A_t)-\tri(A_s)
=
\underbrace{\inn{A_s^2,D_t}}_{\text{DAA}}
+
\underbrace{\inn{A_s,D_t^2}}_{\text{DDA}}
+
\underbrace{\tri(D_t)}_{\text{DDD}}.
\end{equation}
The DAA term has one factor from $D_t$ and two from $A_s$,
the DDA term has two from $D_t$ and one from $A_s$, and the DDD term
has all three from $D_t$. These contributions can be thought of as signed triangle counts {where the sides of the triangles correspond to the respective matrices}, since entries
of $D_t$ corresponding to deletions are negative. For example,
$
\inn{A_s^2,D_t}
=
\sum_{i<j}\sum_{k\ne i,j}
(D_t)_{ij}(A_s)_{ik}(A_s)_{kj},
$
so the DAA term pairs each net update to an edge $\{i,j\}$ with
length-two walks between $i$ and $j$ in the checkpoint graph.

We estimate the three correction terms using private checkpoint information
and the actual update matrix $D_t$.
The DDD-contribution $\tri(D_t)$ is computed exactly for internal
use. For the DDA-contribution, we replace $A_s$ with the noisy
adjacency matrix $\tA_s$ obtained from the tree mechanism.
For the DAA-contribution, we use a private estimate $W_s$ of the
\emph{wedge matrix} $A_s^2$, whose off-diagonal entries count
wedges (paths of length two) between the corresponding vertices
in the checkpoint graph. We call the subroutine producing $W_s$
a \emph{wedge estimator}.
To protect the raw updates in $D_t$, we track the sum of these
contributions with another invocation of the tree mechanism and
use its noisy output as the correction to the checkpoint estimate.
Let $\ell$ denote the number of time steps between consecutive
checkpoints. With the private checkpoint estimates held fixed,
changing one update affects the increments of this sum only until
the next checkpoint, for at most $\ell$ time steps.
This limits the required noise.

It remains to
construct the wedge estimator. This is a key ingredient of our algorithm:
{bringing down the error of the DAA term is especially hard
because the checkpoint adjacency matrix $A_s$ may be much denser than
the update matrix $D_t$.}

\paragraph{Simple wedge estimator: squaring the private adjacency matrix.}
The simplest estimator sets $W_s=\tA_s^2$, squaring the noisy
adjacency matrix to approximate $A_s^2$.
Using it in our algorithm gives error $\widetilde{O}(T^{1/4}n)$,
improving on the $\widetilde{O}(T^{1/3}n)$ guarantee of standard
periodic recomputation.
The DAA-contribution nevertheless remains the main source of error.
To see why, write $\tA_s=A_s+Z_s$, where $Z_s$ is the noise, and expand:
\[
    \tA_s^2 = A_s^2 \; + \!\!\! \underbrace{A_s Z_s + Z_s A_s}_{\text{noise multiplied by $A_s$}} \!\!\! + \;\, Z_s^2.
\]
The effect of the noise $Z_s$ on the error depends on what it is multiplied by. For the DDA-contribution, the noise is weighted by $D_t^2$, which
depends only on the at most $\ell$ updates since the checkpoint.
For DAA, however, the middle term above multiplies $Z_s$ by $A_s$ itself, so error grows with the number of edges in $A_s$, allowing noise to accumulate over many edges of the checkpoint
graph. This motivates a wedge estimator that exploits the sparsity
of changes over short intervals.

\paragraph{Improved wedge estimator: exploiting sparsity of updates.}
In addition to checkpoints every $\ell$ time steps, we introduce
coarser \emph{epochs} of length $\ell_0$, where $\ell$ divides
$\ell_0$. At the start $s_0$ of each epoch, we compute a noisy
adjacency matrix $\coarseA_{s_0}$ and reuse it at every checkpoint
within the epoch. For each such checkpoint $s$, we decompose the wedge matrix as
\[
    A_s^2
    = (A_s-\coarseA_{s_0})^2 - \coarseA_{s_0}^2 + \bigl(A_s \coarseA_{s_0} + \coarseA_{s_0} A_s\bigr).
\]
We privately estimate the last term at the epoch start and track
its subsequent changes using the tree mechanism.
For fixed $\coarseA_{s_0}$, this expression is linear in $A_s$,
so its increments depend only on the edge updates between the checkpoints.
We compute $\coarseA_{s_0}^2$ directly from the private reference,
with no additional privacy cost, and approximate the remaining
quadratic term by $(\tA_s-\coarseA_{s_0})^2$.

Expanding this approximation shows that $Z_s$ is now multiplied by
$A_s-\coarseA_{s_0}$ rather than $A_s$.
This term consists of the change $A_s-A_{s_0}$, involving
at most $\ell_0$ edges, minus the reference noise
$\coarseA_{s_0}-A_{s_0}$.
Thus, the quadratic error involves products with sparse updates
and products of noise matrices, avoiding multiplication by the
potentially dense checkpoint adjacency matrix.
Controlling these terms reduces the error in the DAA-contribution.
Choosing $\ell$ and $\ell_0$ to balance the different sources of
error yields an overall bound of
$\widetilde{O}(T^{3/8}n^{5/8})$.

\subsubsection{Event-level lower bound}

\paragraph{New reconstruction attack.}
We develop a new
reconstruction attack that simplifies and generalizes
the outer-product
reconstruction attack of
Eden et al.~\cite{EdenLRS25}, which in turn builds on the classic reconstruction attack
of Dinur and Nissim \cite{DinurN03}. The attack of \cite{EdenLRS25} was introduced to prove lower bounds on triangle counting in the local model
and subsequently used in \cite{SuppakitpaisarnPHH25} for subgraph counting in the local model and by \cite{RaskhodnikovaS25} to prove lower bounds for triangle counting
in the continual release model. Using our version of the attack would simplify the lower bound constructions in all these works.

The attack of \cite{EdenLRS25} is performed on a {\em static} secret dataset
represented by an
$n \times n$ binary matrix $Y$. The goal of the attack is to reconstruct a large fraction of bits in the sensitive dataset from the answers to {\em outer-product queries.} Each such query is defined by two vectors $u,v\in \{-1,1\}^n$. The query matrix is the outer product of $u$ and $v$, and the
answer to the
query is the inner product of the data
and query matrices, given by $\sum_{i,j\in[n]}
u_i v_j Y_{ij}$.
Eden et al.\ study {\em random} outer product queries, where vectors $u$ and $v$ are selected uniformly and independently. They show that if too many random outer product queries are answered too accurately, then a large fraction of the bits in the secret dataset can be reconstructed, which no DP algorithm should be able to do.

The key technical ingredient in the analysis of their attack is
showing that two data matrices that are far apart in Hamming
distance have substantially different responses to a random
outer-product query with sufficiently large probability.
Since the entries of their random outer-product query matrix are not independent, this requires a
delicate anti-concentration argument.

We generalize and simplify their attack in two ways: we allow
for a rectangular $p \times q$ data matrix $Y$ and use a fixed
collection of query matrices. For the latter, we build on the reconstruction attack of
Dwork and Yekhanin \cite{DworkY08}, who use Hadamard matrices directly as query matrices
to reconstruct
data
from inner-product queries. We instead use the rows of Hadamard matrices in the outer-product construction.
Specifically,
we take two Hadamard matrices $H_p$ and $H_q$
of orders $p$ and $q$, respectively.
Rather than choosing the query vectors $u \in \{-1,1\}^p$
and $v \in \{-1,1\}^q$ randomly, as was done in \cite{EdenLRS25}, we take all $pq$ pairs
obtained by choosing $u$ to be a row of $H_p$ and $v$ to
be a row of $H_q$. This gives a collection of $pq$
query matrices $uv^\top$, whose corresponding query responses
$u^\top Yv$ can be arranged into a matrix
$Z = H_p Y H_q^\top$.
The orthogonality of Hadamard matrices yields a remarkably
simple reconstruction attack: given noisy query responses
$\widehat{Z}$, we simply compute
$\widehat{Y} = \frac{1}{pq} H_p^\top \widehat{Z} H_q$
and round each entry to the nearest bit.
The bound on the reconstruction error follows directly from
the orthogonality of the Hadamard matrices.

\paragraph{Reduction from outer-product queries to triangle counting.} The structure of our reduction follows that of Raskhodnikova
and Steiner \cite{RaskhodnikovaS25}, which uses the sequential embedding technique introduced in Jain et al.~\cite{JainRSS23, JainKRSS23}.
Given a secret dataset $Y$, the reduction constructs a graph stream that encodes $Y$ and the desired outer-product queries so that the triangle counts at various times correspond to answers to the queries. Thus, if there is a continual triangle-counting algorithm that is too accurate, it can be used to provide accurate answers to the outer-product queries and then to mount the reconstruction attack. Therefore, no DP algorithm should be able to do that.
In the reduction, we introduce three sets of vertices
$U,V,W$ of sizes $p,q,w$,
respectively. (See \cref{fig:gadget}.) The edges between $U$ and $V$ encode the data matrix $Y$: we insert an edge between the $i$th vertex of $U$ and the $j$th vertex of $V$ if $Y_{ij}=1$. To answer an outer-product query specified by binary vectors $u \in \{0,1\}^p$ and $v \in \{0,1\}^q$, we connect every vertex of $W$ to the $i$th vertex of $U$ if $u_i=1$ and to the $j$th vertex of $V$ if $v_j=1$. The resulting number of triangles is exactly $w \cdot u^\top Yv$.

By appropriately inserting and deleting edges incident to $W$, we can cycle through all the outer-product queries. Assuming w.l.o.g.\ that $p \geq q$, we can reduce the number of edge updates needed to encode these
queries by keeping the longer query vector $u$ fixed while cycling through all choices of the shorter query vector $v$ using fewer edge updates.
The added flexibility of choosing different $p$ and $q$ enables us to obtain optimal lower bounds that were not achievable using the earlier reconstruction attack.

\subsubsection{Item-level algorithms}

\paragraph{Reducing sensitivity with fractional triangle weights.}
The main idea is to define a proxy statistic that approximates the
triangle count while limiting the influence of any single edge.

We allow
each triangle $\tau$ to contribute a \emph{fractional weight}
$x_\tau \in [0,1]$ and require that the total weight of the triangles
containing any fixed edge be at most $D$. To minimize the approximation error,
we choose weights that maximize the sum of the triangle contributions
subject to these constraints. Writing $\mathcal T(G)$ for the set of triangles
in $G$, we define the proxy by the linear program
\[
\begin{aligned}
    F_D(G) = \max_{x}\quad
        & \textstyle\sum_{\tau \in \mathcal T(G)} x_\tau \\
    \text{subject to}\quad
        & \textstyle\sum_{\tau \in \mathcal T(G), e \in \tau} x_\tau
            \leq D
            && \text{for every } e \in E(G), \\
        & 0 \leq x_\tau \leq 1
            && \text{for every } \tau \in \mathcal T(G).
\end{aligned}
\]
Deleting an edge removes at most $D$ total weight from an optimal solution, and the remaining weights constitute a feasible solution for the resulting graph. Thus, changing a single edge changes $F_D$ by at most $D$. By choosing $D$ appropriately, we obtain a proxy with
substantially lower sensitivity than the triangle count itself. Similar LP-based proxy functions have been used to estimate graph
statistics under \emph{node-level} differential privacy in the single-release setting \cite{KasiviswanathanNRS13, ChenZ13}. To the best of our knowledge, our work is the first to exploit
such proxies in the continual release model.

We apply the standard periodic recomputation technique to this proxy statistic. Balancing the
approximation error of the proxy, the drift between checkpoints, and
the noise from privately releasing the proxy at each checkpoint gives
an error bound of $\widetilde{O}(T^{7/6})$.

\paragraph{Computationally efficient proxy.} One drawback of this approach is that it requires solving a linear
program at each checkpoint. We give an alternative proxy
that admits a more efficient dynamic implementation while achieving the
same asymptotic error bound. It uses the same fractional-weight
approach, but assigns each triangle a weight explicitly. Let
$\deg(\tau) = \max_{v \in V(\tau)} \deg_G(v)$ be the maximum degree
of a vertex of a triangle $\tau$. We set $x_\tau = \min\left\{1,\frac{D}{\deg(\tau)}\right\}$ and $F'_D(G) = \sum_{\tau \in {\cT(G)}
} x_\tau$.

These explicit weights preserve the low sensitivity and worst-case approximation guarantee, and result in the same asymptotic bound via periodic recomputation, at the cost of potentially worse approximation on specific instances.

Assuming $n=\operatorname{poly}(T)$,
{}
computing this proxy directly at each checkpoint by enumerating triangles and summing their
weights gives an amortized computation time of
$\widetilde{O}(T^{7/6})$ per time step.
We improve this to $\widetilde{O}(T)$ expected time per update by dynamically maintaining the weighted triangle count. The main subtlety is that an edge update not only creates or
destroys triangles but can also change the weights of existing triangles. Our implementation accounts for these weight changes
without visiting each affected triangle individually. Details can be found in \cref{sec:item}.

\subsection{Additional Related Work}\label{sec:related}

\paragraph{Continual release model.} Differential privacy under continual observation has been studied for a wide range of problems, including
continual counting
\cite{DworkNPR10, ChanSS11, DworkNRR15, FichtenbergerHU23,
HenzingerUU24, CohenLNSS24, BairaktariDL26, HarrisonL26},
histogram estimation
\cite{CardosoR22, JainRSS23, HenzingerSS25},
various frequency statistics on streams
\cite{BolotFMNT13, Ghazi0NM23, JainKRSS23, EpastoMMMVZ23,
DongLY23, CummingsEMMOZ25, AnderssonJS26},
clustering \cite{TourHS24, EpastoMZ26},
relational queries \cite{DongCLSY24}, and synthetic data
generation \cite{BunGNZ24}.
Many of these techniques also underlie mechanisms used for differentially
private machine learning
\cite{kairouz_practical_2021, denissov_improved_2022,
choquette-choo_multi-epoch_2022, Choquette-ChooG23,
2ZACKMRZ23, PillutlaU2025}. Most of these works focus on worst-case additive error, which is what we study in this paper.
Recent work has also explored alternative accuracy
guarantees, including relative error
\cite{AamandCS26, LiWY26, AryanfardHSS26}
and instance-specific error
\cite{DworkNRR15,JainRSS23, DongLY23, DongCLSY24, AnderssonJS26}.

There is also a line of work on the differentially
private release of graph statistics under continual
observation, including edge counts and degree distributions
\cite{SongLMVC18, FichtenbergerHO21, JainSW24},
triangle and other subgraph counts
\cite{SongLMVC18, FichtenbergerHO21, JainSW24, DongCLSY24},
minimum spanning trees \cite{FichtenbergerHO21},
maximum matchings and $k$-core decompositions
\cite{EpastoLMZ25}, densest subgraphs
\cite{EpastoLMZ25, Zhou26}, and cut-preserving synthetic
graphs \cite{FichtenbergerHU23, ZouLU25}.
Most of these works focus on the partially dynamic model,
in which the stream consists exclusively of edge insertions
or exclusively of edge deletions. The fully dynamic model has received comparatively less
attention, with the first systematic investigation in
\cite{RaskhodnikovaS25}, who study several statistics including triangle counts, degree
histograms, the number of connected components, and
the size of maximum matchings. Their main technical
contributions are new techniques for establishing
lower bounds in the fully dynamic model. More recently, \cite{AnderssonJS26} also study triangle
counting in the fully dynamic model, with a focus on
instance-specific accuracy guarantees.

\paragraph{Event-level vs.\ item-level privacy.}
While event-level privacy intuitively seems much easier to
enforce than item-level privacy, exploiting the weaker
privacy guarantee is challenging because even a single
update can affect the statistic at every subsequent time
step. For many fundamental problems, this persistent
influence necessitates substantial additive error for fully dynamic streams even under
event-level privacy \cite{JainKRSS23,RaskhodnikovaS25}.
For several of these problems, lower bounds for
\emph{output-determined} algorithms show that improving
upon the item-level additive error bounds requires exploiting
information about the stream beyond the trajectory of
the statistic \cite{RaskhodnikovaS25,HenzingerSS25}.\footnote{An algorithm is \emph{output-determined} if its
output distributions are approximately the same on streams
with the same sequence of statistic values.}
How to exploit such additional information to achieve
smaller worst-case additive error under event-level privacy
has been highlighted as an important open question in
several works \cite{JainKRSS23,CummingsEMMOZ25,
RaskhodnikovaS25,AnderssonJS26,AamandCS26}.
Our \emph{checkpoint and interpolate} framework provides
a new approach to exploiting event-level
privacy that goes beyond the class of output-determined algorithms.

\paragraph{Differential privacy for graphs in the central model.}
There is a substantial body of work on the differentially
private release of graph statistics in the central model,
under both edge- and node-level privacy
\cite{NissimRS07, HayLMJ09, KasiviswanathanNRS13,
BlockiBDS13, ChenZ13, RaskhodnikovaS16, KarwaRSY14,
RastogiHMS09, BorgsCSZ18}.
In particular, LP-based proxies similar to the one we
propose for item-level privacy (see \Cref{eq:lp}) were
first explored in the context of node differential
privacy to reduce the sensitivity of graph statistics
\cite{ChenZ13, KasiviswanathanNRS13}. Our LP-based proxy $F_D$ is also a special case of the LP formulation for relational queries in \cite[Section 6]{DongFYTM22},
but that work does not formally analyze its approximation
error for specific statistics. Our second proxy, $F'_D$, assigns weights to triangles
based on the degrees of their vertices.
Degree-based weighting of triangles has also been explored
in \cite{ProserpioGM14}, albeit with a different choice
of weights and without a formal analysis of accuracy.
To the best of our knowledge, such proxies have not
previously been used in the continual release model,
nor have the computational advantages of degree-based
weighting over LP-based proxies been explored.

\paragraph{Local Privacy.} Our \emph{checkpoint and interpolate} framework uses noisy estimates of the adjacency matrix to estimate changes in triangle counts between checkpoints.
This resembles triangle counting under local
edge differential privacy, where the statistic is estimated
from privatized edge information
\cite{ImolaMC21,EdenLRS25, ChenP26}. In particular, \cite{ChenP26} also exploit the idea of privately estimating correction terms to cancel dominant sources of error arising from the noisy adjacency matrix.
Functions of noisy adjacency matrices have additionally been used to estimate graph statistics under the stronger guarantee of local \emph{node} differential privacy \cite{RaskhodnikovaSWZ26}, and counts of triangles have also been studied under this guarantee \cite{RaskhodnikovaSWZ27}.
In contrast to these works, we use noisy adjacency matrices as intermediate quantities to improve accuracy under continual observation.

\subsection{Organization}
\cref{sec:prelims} gives
preliminaries on differential privacy and graph streams.
\cref{sec:event-level-algorithms} develops our checkpoint-and-interpolate framework, which yields event-level algorithms with optimal error.
In \cref{sec:lower} we present our new reconstruction attack, a simplification and generalization of attacks based on outer-product queries, which establish lower bounds that show the optimality of our framework.
\cref{sec:item} presents our item-level algorithms and upper bound.
\Cref{sec:dp-prelims,sec:prob-results,sec:matrix-identities} contain additional bounds and tools we use in the paper, and \Cref{sec:deferred-event-level} gives deferred proofs from \Cref{sec:event-level-algorithms}.

\section{Preliminaries}\label{sec:prelims}

In this section, we define our notation and model, and state the tools our algorithms use. See \Cref{sec:dp-prelims} for additional background on differential privacy.

\paragraph{Notation.} Let $[n]:=\{1, \ldots, n\}$.
For symmetric matrices $A, B \in \R^{n \times n}$ with zero diagonal, define
$$
\tri(A) = \sum_{i < j < k \in [n]} A_{ij} A_{ik} A_{jk}, \qquad \inn{A, B} = \sum_{i < j \in [n]} A_{ij} B_{ij}, \qquad \|A\| = \sqrt{\inn{A, A}}.
$$
That is, $\inn{\cdot, \cdot }$ and $\|\cdot \|$ are the inner product and Euclidean norm on the vectors of the $\binom{n}{2}$ entries above the diagonal.
We identify a graph $G = ([n], E)$ with its adjacency matrix. If $A$ is the adjacency matrix of $G$, then $\tri(A)$ is the number of triangles in $G$. {We also write $\cT(G)$ to denote the set of triangles in $G$, so that $\tri(A) = |\cT(G)|$.}
For $i \neq j$, we also let $e_{ij}$ be the symmetric $n \times n$ matrix with ones in positions $(i,j)$ and $(j,i)$ and zeros elsewhere.

\subsection{Continual Release on Dynamic Graphs}

We say that two simple graphs $G$ and $G'$ are \emph{edge neighbors}, denoted $G \sim G'$, if one can be obtained from the other by adding or removing a single edge.

\begin{definition}[Dynamic graph sequence]
\label{def:dynamic-graph-seq}
Let $n, T \in \N$ and $G_0 = ([n], \emptyset)$. A \emph{dynamic graph sequence} is a $T$-tuple $\mathbf G = (G_1, \ldots, G_T)$ of graphs $G_t = ([n], E_t)$ such that, for all $t \in [T]$, either $G_{t} \sim G_{t-1}$ or $G_{t} = G_{t-1}$.
\end{definition}

Equivalently, $\mathbf G$ is given by a stream of $T$ updates, where the update at time $t$ inserts an edge, deletes an edge, or is a no-op ($G_{t} = G_{t-1}$). Write $A_t$ as the adjacency matrix of $G_t$, so that $A_0$ is the all-zeros matrix, and write $\mathbf G[1:t] = (G_1, \ldots, G_t)$.

\begin{definition}[Continual release algorithm]
    A \emph{continual release algorithm} $\cA$ receives an update at each timestep $t$ and outputs $\cA(\mathbf G[1:t])$, which depends only on the updates so far. We write $\cA(\mathbf G) = (\cA(\mathbf G[1:t]))_{t \in [T]}$ to denote the sequence of all $T$ outputs of $\cA$.
\end{definition}

\paragraph{Triangle counting and accuracy.} In the problem $\TriCount$, a continual release algorithm must output, at each time $t \in [T]$, an estimate of $\tri(A_t) = |\cT(G_t)|$. We measure the error as worst-case additive error over all timesteps simultaneously.

\begin{definition}[Accuracy]\label{def:accuracy}
Let $\alpha \geq 0$ and $\beta \in [0, 1)$.
A continual release algorithm $\cA$ is $(\alpha, \beta)$-accurate for $\TriCount$ if, for every dynamic graph sequence {$\mathbf{G}$}
of length $T$ on $[n]$, we have
\[
    \Pr_{\text{coins of $\cA$}} \left[ \max_{t \in [T]} \left|\cA(\mathbf G[1:t]) - \tri(A_t) \right| \leq \alpha \right] \geq 1 - \beta.
\]
We say that $\cA$ is \emph{$\alpha$-accurate} if it is $(\alpha, \frac{1}{10})$-accurate.
\end{definition}

\paragraph{Differential privacy.} Differential privacy (DP) is defined with respect to neighboring inputs, which differ in the data of a single individual. Intuitively, for a differentially private algorithm, changing one individual's data barely changes the distribution of the algorithm's output, so an observer learns little about that individual from it.

\begin{definition}[$(\eps,\delta)$-indistinguishability]\label{def:indistinguishable}
Let $\eps>0$ and $\delta\in[0,1]$. Two distributions $P,Q$ over outcome space $\cY$ are \emph{$(\eps,\delta)$-indistinguishable}, denoted $P\simed Q$, if for all $Y\subseteq\cY$, we have
\[
    P(Y)\le e^\eps Q(Y)+\delta
    \ \ \text{and}\ \
    Q(Y)\le e^\eps P(Y)+\delta.
\]
We also write $R_1\simed R_2$ for random variables $R_1$ and $R_2$ with $(\eps,\delta)$-indistinguishable distributions.
\end{definition}

\begin{definition}[Differential privacy (DP) \cite{DworkMNS16}]
\label{def:dp-batch}
Let $\eps>0$ and $\delta\in[0,1]$. A randomized algorithm $\cA:\cU^*\to\cY$ is $(\eps,\delta)$-DP if $\cA(x)\simed \cA(x')$ for every pair of neighboring inputs $x,x'\in\cU^*$.
\end{definition}

\paragraph{Edge privacy for dynamic graphs.} We use two notions of neighboring dynamic graph sequences.

\begin{definition}[Event-level and item-level edge neighbors]
Let $\mathbf G$ and $\mathbf G'$ be dynamic graph sequences with adjacency matrices $(A_t)_{t \in [T]}$ and $(A_t')_{t \in [T]}$. The two sequences are
\begin{itemize}
    \item \emph{event-level edge neighbors} if there exist $u \neq v \in [n]$, a sign $\gamma \in \{ \pm 1\}$ and times $1 \leq t_1 \leq t_2 \leq T$ such that $A_t - A_t' = \gamma e_{uv}$ for all $t \in \{t_1, \ldots, t_2\}$, and $A_t = A_t'$ for all other $t \in [T]$;
    \item \emph{item-level edge neighbors} if there are $u \neq v \in [n]$ with $A_t - A_t' \in \{-e_{uv}, 0, e_{uv}\}$ for all $t \in [T]$.
\end{itemize}
\end{definition}

\begin{definition}[Edge-DP for continual release]
    Let $\eps > 0$ and $\del \in [0, 1)$. A continual release algorithm $\cA$ is \emph{event-level} (resp. \emph{item-level}) $(\eps, \del)$-edge-DP if $\cA(\mathbf G) \approx_{\eps, \del} \cA(\mathbf G')$ for every pair of event-level (resp. \emph{item-level}) edge neighbors $\mathbf G$ and $\mathbf G'$.
\end{definition}

\subsection{Privacy Tools}

The $\ell_2$-sensitivity of a function $f$ with values in $\R^k$ is $\max \|f(x) - f(x')\|_2$ over all pairs of neighboring inputs $x,x'$; we also call it the \emph{global sensitivity}. For a function of a graph, the neighboring inputs are edge neighbors. For example, adding or removing an edge $\{u, v\}$ creates or destroys exactly the triangles $\{u, v, w\}$ where $w$ is a common neighbor of $u$ and $v$, so the triangle count has sensitivity $n-2$. {Throughout, we let $c_{\eps,\del} = \sqrt{2\ln(1.25/\del)}/\eps$.}

\paragraph{Tree mechanism.}
Let $\mathcal X$ be either $\R$ with norm $|\cdot|$, or the set of symmetric $n \times n$ matrices with zero diagonal (with norm $\|\cdot\|$ above).

\begin{lemma}[Tree mechanism \cite{DworkNPR10,ChanSS11}]
\label{lem:tree-mech}
Let $\varepsilon,\delta\in(0,1)$ be privacy parameters, $T\in\mathbb N$ be the time horizon, and $\Delta>0$ be a sensitivity bound. There is an online algorithm $\treemech$ that,
on input $\mathbf x = (x_1, \ldots, x_T) \in\mathcal X^T$, outputs for all $0\le s<t\le T$ an estimate $\treemech(s,t)$ such that
\begin{itemize}
\item (Privacy) For all $\mathbf x, \mathbf x'\in\mathcal X^T$ with $\sum_{t\in[T]}\|x_t-x'_t\|\le\Delta$, the outputs
      $(\treemech(s,t))_{s<t}$ on $\mathbf x$ and $\mathbf x'$ are $(\varepsilon,\delta)$-indistinguishable;
\item (Accuracy) For all $0 \le s < t \le T$, we have $\treemech(s,t)-\sum_{t'=s+1}^{t}x_{t'}\sim \cN(0,\sigma^2 I)$ with
      $\sigma \le 3\, c_{\varepsilon,\delta}\,\Delta\log T$.
\end{itemize}
\end{lemma}

\section{Event-Level Algorithms}
\label{sec:event-level-algorithms}

In this section we develop a new technique for privately releasing statistics under continual observation, which we term \emph{checkpoint-and-interpolate}. We use it to prove \cref{thm:event-level-ub}, which, combined with our lower bounds in \cref{sec:lower} establishes the optimal $\linf$-error required for event-level edge-private triangle counting.

\begin{theorem}
\label{thm:event-level-ub}
Let $n, T \in \mathbb{N}$, $\eps \in (0, 1)$, and $\delta \in (0, 1)$. There is an event-level $(\eps, \del)$-edge-DP algorithm that is $\alpha$-accurate for triangle counting in
fully dynamic graph streams
with
\[
    \alpha
    =
    \widetilde O_{\eps,\del} \left( \min \{T, T^{3/8} n^{5/8}, T^{1/4} n, n^2 \} \right).
\]
{Moreover, the algorithm runs in time $O(n^\omega + n^2 \log T)$ per timestep, where $\omega$ is the matrix multiplication constant.}
\end{theorem}

At a high level, our framework starts from
the periodic recomputation approach \cite{ChanSS11,JainKRSS23,RaskhodnikovaS25}, which releases a noisy triangle count at regularly spaced checkpoints.
It then goes substantially beyond this approach by also privately estimating the change in the count between checkpoints, which is
nontrivial as changing one edge can affect the triangle count at all subsequent updates.
{We instead estimate the change indirectly by privately estimating the adjacency matrix $A_s$ and wedge matrix $A_s^2$ at each checkpoint $s$.}
The
\emph{wedge estimator}
is a key contributor to the framework's accuracy, and we develop two wedge estimators that together yield the middle two terms in the theorem's bound, which {are optimal} in the regime $T\in[n,n^4]$.

\cref{sec:check-interp} presents the checkpoint-and-interpolate framework and analyzes its guarantees
for arbitrary wedge estimators.
\cref{sec:simple-wedge-estimator} gives a simple wedge estimator that squares the noisy adjacency matrix, yielding the $\wt O(T^{1/4}n)$ term.
\cref{sec:better-wedge-estim} gives an improved wedge estimator that yields the $\wt O(T^{3/8}n^{5/8})$ term.
In \cref{sec:other-algs} we present the (simpler) algorithms for short and long streams, which
yield the bounds of $\wt O(T)$ and $\wt O(n^2)$.
We combine all four algorithms in \cref{sec:pf-event-ub} to complete the proof of \cref{thm:event-level-ub}.

\subsection{Checkpoint-and-Interpolate Framework}
\label{sec:check-interp}

We now present our checkpoint-and-interpolate framework.
\Cref{alg:simple} splits the stream into {\emph{blocks}}
consisting of $\ell$ consecutive updates; {we call the start $s$ of each block a \emph{checkpoint}.} At each checkpoint $s$, it releases a noisy adjacency matrix $\tA_s \approx A_s$ via the tree mechanism and an estimate $Y_s \approx \tri(A_s)$ of the triangle count at time $s$.
To estimate the triangle count at time $t$ in the block,
it outputs $Y_s$ plus a private estimate of the change in the triangle count $\tri(A_t) - \tri(A_s)$,
which it computes from $\tA_s$ and the updates $D_t = A_t - A_s$ since the checkpoint.
To see how \Cref{alg:simple} estimates $\tri(A_t) - \tri(A_s)$,
by \Cref{lem:tri}\ref{item:tri-expansion} we have
\begin{equation}
\label{eqn:new-triangles}
\tri(A_t) - \tri(A_s) = \inn{A_s^2, D_t} + \inn{A_s, D_t^2} + \tri(D_t).
\end{equation}
The three terms count the number of new triangles, consisting of one, two, and three $D_t$-sides, respectively. For example, the first term $\inn{A_s^2, D_t} = \sum_{i<j} (D_t)_{ij} \sum_{k \neq i,j} (A_s)_{ik} (A_s)_{kj}$ counts the number of \emph{wedges} of $A_s$ (paths of length two, counted by $A_s^2$) that are closed by a new edge in $D_t$.
\Cref{alg:simple} privately estimates
$\inn{A_s, D_t^2}$ using $\tA_s$ in place of $A_s$, and estimates $\inn{A_s^2, D_t}$ using a wedge estimate $W_s \approx A_s^2$, which is computed by a \emph{wedge estimator} $\cW$. The simplest wedge estimator outputs $W_s = \tA_s^2$.
\cref{thm:checkpoint-and-interpolate}'s error bound shows that the wedge estimator drives our algorithm's error; we analyze the resulting guarantees for this simple estimator in \cref{sec:simple-wedge-estimator} and for an improved estimator in \Cref{sec:better-wedge-estim}.

\begin{algorithm}[!htbp]
\caption{Checkpoint-and-interpolate algorithm}
\label{alg:simple}
\begin{algorithmic}[1]
\Statex \textbf{Parameters:} Privacy parameters $\eps, \del \in (0,1)$; $n, T \in \mathbb{N}$; checkpoint length $\ell$ dividing $T$; a wedge estimator $\cW$ with privacy parameters $(\frac{2\eps}{5}, \frac{2 \del}{5})$ and output bound $\mu_W$ as in \Cref{def:wedge-estimator}.
\Statex \textbf{Input:} Dynamic graph sequence $\mathbf G = (G_1, \ldots, G_T)$ on $[n]$, with adjacency matrices $A_t$.
\Statex \textbf{Output:} An estimate of $\tri(A_t)$ at each timestep $t \in [T]$.
\State Let $\cdp = c_{\eps/5, \del/5}$, and let $\tau$ be the clipping threshold of \Cref{lem:noisy-adj} for parameters $(\frac{\eps}{5}, \frac{\del}{5})$, and let $\Delta = 2 \mu_W + 6 n \tau + 4 \ell \tau$.
\State Start independent instances $\mechadj^A$ of \Cref{lem:noisy-adj} with privacy parameters $(\frac{\eps}{5}, \frac{\del}{5})$, and $\treemech_Q$ of \Cref{lem:tree-mech} with parameters $(\frac{\eps}{5}, \frac{\del}{5}, T, \Delta)$, and $\cW$.
\For{$t = 1, \ldots, T$}
\State Let $s \gets \ell \lfloor (t-1)/\ell \rfloor$.
    \If{$t - 1 = s$} \Comment{\commentstyle{Start of a new checkpoint}}
        \State $\tA_s \gets \mechadj^A(\mathbf G[1:s])$. \Comment{\commentstyle{$\tA_s$ estimates adjacency matrix $A_s$}}
        \State $Y_s \gets \tri(A_s) + \cN\big(0,\, \cdp^2 \frac{n^2 T}{\ell}\big)$. \Comment{\commentstyle{$Y_s$ estimates $\tri(A_s)$}}\label{line:simple-checkpoint}
        \State $W_s \gets \cW(\mathbf G[1:s], \tA_s)$ \Comment{\commentstyle{$W_s$ estimates $A_s^2$}}
    \EndIf
    \State Let $D_t \gets A_t - A_s$ and $Q_t \gets \inn{W_s, D_t} + \inn{\tA_s, D_t^2} + \tri(D_t)$.
    \State Feed $Q_t - Q_{t-1}$ to $\treemech_Q$, where $Q_s = 0$.
    \State \textbf{Output} $Y_s + \treemech_Q(s, t)$. \Comment{\commentstyle{Estimates $\tri(A_s) + (\tri(A_t) - \tri(A_s))$}}
\EndFor
\end{algorithmic}
\end{algorithm}

\Cref{alg:simple} uses an estimator for the noisy adjacency matrix with the following guarantees.

\begin{lemma}[Noisy adjacency matrices]
\label{lem:noisy-adj}
Let $\eps, \del \in (0, 1)$ and $n, T \in \mathbb N$, and let $\tau = 1 + 6\cedp\log T\sqrt{2\ln(200Tn^2)}$. There exists an event-level $(\eps, \del)$-edge-DP algorithm $\mechadj$ such that, on every dynamic graph sequence $\mathbf G = (G_1, \ldots, G_T)$ on $[n]$, the following hold.
\begin{enumerate}[label=(\alph*)]
    \item \label{item:adj-bounded} All outputs $\mechadj(\mathbf G[1:t])$ are symmetric matrices with zero diagonal and entries in $[-\tau, \tau]$.
    \item \label{item:adj-gaussian} There are random matrices $Z_t \sim \cN(0, \sigma^2 I)$ for some $\sigma \leq 6\cedp\log T$ such that, with probability at least $0.99$, we have $\mechadj(\mathbf G[1:t]) = A_t + Z_t$ for all $t \in [T]$.
\end{enumerate}
\end{lemma}

We defer the proof of \cref{lem:noisy-adj} to \cref{sec:deferred-check-interp}.
We now formally define wedge estimators, which are private algorithms that estimate $A_s^2$.

\begin{definition}[Wedge estimator]
\label{def:wedge-estimator}
Let $\eps_W, \del_W \in [0, 1)$, and $\wedgeoutputbd_W, \wedgeerr_W \geq 0$. A \emph{wedge estimator} with privacy parameters $(\eps_W, \del_W)$, output bound $\wedgeoutputbd_W$ and error bound $\wedgeerr_W$ is an algorithm $\cW$ that, at the start $s$ of each block of \Cref{alg:simple}, receives {$\mathbf G[1:s]$ and} a noisy adjacency matrix $\tA_s$ and outputs a symmetric matrix $W_s$ as an estimate of the wedge count matrix $A_s^2$, such that the following hold:
\begin{enumerate}[label=(\alph*)]
    \item \label{item:wedge-private} \emph{(Private.)} For every fixed sequence of matrices $(\tA_s)_s$, the sequence of outputs $(W_s)_s$ is event-level $(\eps_W, \del_W)$-edge-DP.
    \item \label{item:wedge-bounded} \emph{(Bounded.)} All entries of all matrices $W_s$ are in $[-\mu_W, \mu_W]$.
    \item \label{item:wedge-accurate} \emph{(Accurate.)}
    With probability at least $\frac{24}{25}$, for every block start $s$ and every time $t$ in the block starting at $s$, we have $|\inn{W_s, D_t} - \inn{A_s^2, D_t}| \leq \gamma_W$.
    That is, the number of new triangles with one new side, $\inn{A_s^2, D_t}$ (as in \Cref{eqn:new-triangles}), is estimated up to additive error $\gamma_W$.
\end{enumerate}

\end{definition}

The following theorem gives the guarantees of \Cref{alg:simple} for an arbitrary wedge estimator. We apply it to the simple wedge estimator $\wedgesimple$ that outputs $W_s \approx \tA_s^2$ in \Cref{sec:simple-wedge-estimator}, and to a more accurate wedge estimator $\wedgebetter$ in \Cref{sec:better-wedge-estim}.

\begin{theorem}[Checkpoint-and-interpolate]
\label{thm:checkpoint-and-interpolate}
Let $\eps, \del \in (0, 1)$, $n, T \in \N$, and let $\ell$ divide $T$. Let $\cW$ be a wedge estimator with privacy parameters $(\frac{2\eps}{5}, \frac{2\del}{5})$, output bound $\wedgeoutputbd_W$, and error bound $\wedgeerr_W$. Then \Cref{alg:simple} with $\cW$ is event-level $(\eps, \del)$-edge-DP and is $\alpha$-accurate for $\TriCount$, where
$$
\alpha = \tilde O_{\eps,\del} \left(n \sqrt{T/\ell} + \ell + \wedgeoutputbd_W + \wedgeerr_W \right).
$$
\end{theorem}

We defer the proof of privacy to \cref{sec:deferred-check-interp}, and present the proof of accuracy below.

\begin{lemma}[Privacy of \Cref{alg:simple}]
\label{lem:privacy-checkpoint-interp}
Given a wedge estimator $\cW$ with privacy parameters $(\frac{2\eps}{5}, \frac{2\del}{5})$, \Cref{alg:simple} with $\cW$ is event-level $(\eps, \del)$-edge-DP.
\end{lemma}

\begin{lemma}[Accuracy of \Cref{alg:simple}]
\label{lem:acc-checkpoint-interp}
Let $\cW$ be a wedge estimator with privacy parameters $(\frac{2\eps}{5}, \frac{2 \del}{5})$, output bound $\wedgeoutputbd_W$, and error bound $\wedgeerr_W$. Let $\cdp$ and $\tau$ be as in \Cref{alg:simple}, let $\bar\sigma = 6 \cdp \log T$, and let $\Delta = 2 \wedgeoutputbd_W + 6n \tau + 4 \ell \tau$. Then $\Cref{alg:simple}$ with $\cW$ is $\alpha$-accurate for $\TriCount$, where
\[
    \alpha = O \left(\sqrt{\log T} \left(\cdp n \sqrt{T / \ell} + \cdp \Delta \log T + \bar\sigma \ell \right) + \wedgeerr_W \right).
\]
\end{lemma}

\begin{proof}[Proof of \cref{lem:acc-checkpoint-interp}]
Fix $\mathbf G$ and a time $t$ in the block that starts at time $s$, and write $\Gamma_t = \tri(A_t) - \tri(A_s)$.
We split the error $\alpha_t = (Y_s + \treemech_Q(s, t)) - \tri(A_t)$ at time $t$ into three terms:
\begin{equation}
\label{eq:error-split}
\alpha_t = \underbrace{\big(Y_s - \tri(A_s)\big)}_{\text{checkpoint error}} \;\;+\;\; \underbrace{\big(\treemech_Q(s,t) - Q_t\big)}_{\text{correction error}} \;\;+\!\! \underbrace{\big(Q_t - {\Gamma_t}\big)}_{\text{approximation error}}\!\!\!\!\!.
\end{equation}
We bound each term with high probability, simultaneously for all times $t \in [T]$.

\textit{(Checkpoint error.)} The checkpoint error $Y_s - \tri(A_s)$ is distributed as $\cN(0, \cdp^2 n^2 T/\ell)$. Applying \Cref{lem:gauss-concen} and a union bound over the at most $T$ checkpoints $s$, with probability at least $0.99$ we get $|Y_s - \tri(A_s)| \leq \sqrt{2 \ln(200 T)} \cdot \cdp n \sqrt{T/\ell}$ for all $s$.

\textit{(Correction error.)} By \Cref{lem:tree-mech}, the correction error $\treemech_Q(s, t) - Q_t$ is Gaussian with standard deviation at most $3\cdp\Delta\log T$.
So, by \Cref{lem:gauss-concen} and a union bound over $t \in [T]$, with probability at least $0.99$ we have $|\treemech_Q(s, t) - Q_t| \leq \sqrt{2 \ln(200T)} \cdot 3 \cdp\Delta\log T$ for all $t$.

\textit{(Approximation error.)} By \Cref{lem:noisy-adj}\ref{item:adj-gaussian}, with probability at least $0.99$, we have $\tA_s = A_s + Z_s$ for all $s$, where the entries of $Z_s$ are independent mean-zero Gaussians with variance at most $\bar \sigma^2$. Conditioned on this event, by \Cref{eqn:new-triangles} and the definition of $Q_t$, we have
\begin{align*}
    Q_t - \Gamma_t
    &= \left(\inn{W_s, D_t} + \inn{\tA_s, D_t^2} + \tri(D_t)\right) - \left(\inn{A_s^2, D_t} + \inn{A_s, D_t^2} + \tri(D_t)\right) \\
    &= \underbrace{\inn{W_s - A_s^2, D_t}}_{\text{one new side}} + \underbrace{\inn{\tA_s - A_s, D_t^2}}_{\text{two new sides}} \\
    &= \inn{W_s - A_s^2, D_t} + \underbrace{\inn{Z_s, D_t^2}}_{E_{DZ}}.
\end{align*}
That is, the approximation error is the sum of the errors in estimating the new triangles with one and with two new sides; the triangles  with three new sides are counted exactly.
The first term $\inn{W_s - A_s^2, D_t}$ depends on the wedge estimator $W_s$; by \Cref{def:wedge-estimator}\ref{item:wedge-accurate}, with probability at least $\frac{24}{25}$, it is at most $\wedgeerr_W$ in magnitude for all $t$ simultaneously. The second term, denoted $E_{DZ}$, is the same for every wedge estimator $W_s$. (In general, we write $E_{XY}$ for a term that sums over triangles whose sides come from $D_t$, $X$, and $Y$.) Written out, we have
$
E_{DZ} = \inn{Z_s, D_t^2} = \sum_{i < j} (Z_s)_{ij} \sum_{k \neq i,j} (D_t)_{ik} (D_t)_{kj},
$
so $E_{DZ}$ sums over triangles with one $Z_s$-side and two $D_t$-sides.

For $i \in [n]$, let $\deg_{D_t}(i)$ be the degree of node $i$ in the graph given by $D_t$, i.e., the number of $j \in [n]$ with $(D_t)_{ij} \neq 0$. Since this graph has at most $\ell$ edges, we have $\sum_{i \in [n]} \deg_{D_t}(i) \leq 2 \ell$. The entries $(Z_s)_{ij}$ are independent with variance at most $\bar\sigma^2$ (by \Cref{lem:noisy-adj}\ref{item:adj-gaussian}), so $\Var(E_{DZ}) \leq \bar\sigma^2 \sum_{i < j} b_{ij}^2$, where $b_{ij}$ is the number of nodes $k$ such that $\{i,k\}$ and $\{j,k\}$ are both edges in $D_t$. Since $b_{ij} \leq \min \{\deg_{D_t}(i), \deg_{D_t}(j)\}$, we have $b_{ij}^2 \leq \deg_{D_t}(i) \deg_{D_t}(j)$, so
$$
\Var(E_{DZ}) \leq \bar\sigma^2 \sum_{i<j \in [n]} \deg_{D_t}(i) \deg_{D_t}(j) \leq \frac{1}{2} \bar\sigma^2 \left(\sum_{i \in [n]} \deg_{D_t}(i)\right)^2 \leq \frac{1}{2} \bar\sigma^2 (2 \ell)^2 = 2 \bar\sigma^2 \ell^2.
$$
The term $E_{DZ}$ is a linear combination of the entries of $Z_s$, so it is a mean-zero Gaussian with standard deviation at most $\sqrt{2} \bar \sigma \ell$. So by \Cref{lem:gauss-concen} and a union bound over $t \in [T]$, with probability at least $0.99$ we have $|E_{DZ}| \leq \sqrt{2 \ln(200T)} \cdot \sqrt{2} \bar\sigma \ell$ for all $t$.

\textit{(Combining.)} By a union bound over the failures of the bounds and events above, with probability at least $1 - \frac{1}{25} - \frac{4}{100} \geq \frac{9}{10}$, we have, for all $t \in [T]$,
$$
|\alpha_t| \leq \sqrt{2 \ln(200 T)} \left(\cdp n \sqrt{T/\ell} + 3 \cdp \Delta \log T + \sqrt{2} \bar\sigma \ell \right) + \wedgeerr_W,
$$
which gives the claimed bound.
\end{proof}

We now prove \Cref{thm:checkpoint-and-interpolate}.
\begin{proof}[Proof of \Cref{thm:checkpoint-and-interpolate}]
Privacy follows by \Cref{lem:privacy-checkpoint-interp}.
{B}y \Cref{lem:acc-checkpoint-interp}, \Cref{alg:simple} is $\alpha$-accurate with $\alpha = O \left(\sqrt{\log T} \left(\cdp n \sqrt{T / \ell} + \cdp \Delta \log T + \bar\sigma \ell \right) + \wedgeerr_W \right)$.
Since $\cdp, \bar\sigma$ and $\tau$ are
polylog in $n, T, 1/\delta$ and polynomial in $1/\epsilon$,
and since $\Delta = 2 \wedgeoutputbd_W + 6 n \tau + 4 \ell \tau$, we have
$\alpha = \tilde O_{\eps, \del}(n \sqrt{T/\ell} + \ell + \wedgeoutputbd_W + \wedgeerr_W)$.
\end{proof}

\subsection{Simple Wedge Estimator}
\label{sec:simple-wedge-estimator}

In this subsection we present the simple wedge estimator $\wedgesimple$ that outputs $W_s = \tA_s^2$ and prove guarantees of \Cref{alg:simple} equipped with it.
We first state the guarantees of \Cref{alg:simple} using $\wedgesimple$, which we prove at the end of this subsection.
\begin{theorem}[Checkpoint-and-interpolate with simple wedge estimator]
\label{thm:ci-simple-wedge}
    Let $\eps, \del \in (0, 1)$, $n, T \in \N$, and let $\ell$ divide $T$. Then \Cref{alg:simple} with $\wedgesimple$ is event-level $(\eps, \del)$-edge-DP and is $\alpha$-accurate for $\TriCount$, where
    $$
    \alpha = \tilde O_{\eps, \del}\left(n\sqrt{T/\ell} + \sqrt{\ell \cdot \min\{T, n^2\}} + \ell\right).
    $$
\end{theorem}

We now establish the guarantees of $\wedgesimple$.

\begin{lemma}[Simple wedge estimator]
\label{lem:simple-wedge}
Let $\cdp$ and $\tau$ be as in \Cref{alg:simple}, and let $\bar\sigma =  6 \cdp \log T$. The simple wedge estimator $\wedgesimple$ that outputs $W_s = \tA_s^2$ is a wedge estimator with privacy parameters $(0,0)$, output bound $\wedgeoutputbd_W = n \tau^2$, and error bound
$\wedgeerr_W = O \left(\log T \cdot (\bar\sigma \sqrt{\ell \cdot \min \{n^2, T\}} + \bar\sigma^2 \sqrt{n \ell}) \right)$.
\end{lemma}

We prove \cref{lem:simple-wedge} in \cref{sec:deferred-simple-wedge} and supply a sketch here.

\begin{proof}[Proof sketch.]
The privacy guarantee follows immediately by postprocessing since $W_s = \tA_s^2$ is a function of $\tA_s$ alone.
Writing $\tA_s = A_s + Z_s$, the error
that \Cref{def:wedge-estimator}\ref{item:wedge-accurate} asks us to bound is
\[
    \inn{W_s, D_t} - \inn{A_s^2, D_t}
    = \inn{\tA_s^2 - A_s^2, D_t}
    = \underbrace{\inn{A_s Z_s + Z_s A_s, D_t}}_{E_{AZ}} + \underbrace{\inn{Z_s^2, D_t}}_{E_{ZZ}}.
\]
We roughly follow a sparse analogue of the analysis used for triangle counting with local edge DP~\cite{EdenLRS25}, adapted to the sparse matrix
$D_t$.
The $E_{AZ}$ term dominates the error since it sums over triangles with one $D_t$-side, one $Z_s$-side, and one $A_s$-side. The graphs corresponding to $D_t$ and $A_s$ have at most $\ell$ edges and $\min \{n^2, T\}$ edges respectively, resulting in the error term $\wt O(\sqrt{\ell \cdot \min\{n^2, T\}})$. The term
$E_{ZZ}$ is a sum over triangle with one $D_t$-side and two $Z_s$-sides, and there are $\ell$ choices for the $D_t$-side and $n$ for the third vertex, so $E_{ZZ}$ contributes error $\wt O(\sqrt{n\ell})$.
\end{proof}

We now prove \Cref{thm:ci-simple-wedge}, which establishes the guarantees of \Cref{alg:simple} with $\wedgesimple$.

\begin{proof}[Proof of \Cref{thm:ci-simple-wedge}]
By \Cref{lem:simple-wedge}, the wedge estimator $\wedgesimple$ is a wedge estimator
with privacy parameters $(0,0)$,
so it also has privacy parameters $(\frac{2\eps}{5}, \frac{2\del}{5})$.
Thus by \Cref{thm:checkpoint-and-interpolate} and \Cref{lem:simple-wedge}, \Cref{alg:simple} with $\wedgesimple$ is event-level $(\eps, \del)$-edge-DP and is $\alpha$-accurate, where
\[
    \alpha = \tilde O_{\eps, \del}\left(n\sqrt{T/\ell} + n + \ell + \sqrt{\ell \cdot \min\{n^2, T\}} + \sqrt{n\ell}\right),
\]
as $\cdp, \bar\sigma, \tau$ are polylog in $n, T, 1/\del$ and polynomial in $1/\eps$, giving
\[\alpha = \tilde O_{\eps, \del}\left(n\sqrt{T/\ell} + \sqrt{\ell \cdot \min\{T, n^2\}} + \ell\right)\]
since $\sqrt{n \ell} \leq \sqrt{\ell \cdot \min\{n^2, T\}}$ if $n \leq T$ and $\sqrt{n \ell} \leq n \sqrt{T/\ell}$ if $n > T$.
\end{proof}

\subsection{An Improved Wedge Estimator via Epochs}
\label{sec:better-wedge-estim}

In this section we present an improved wedge estimator $\wedgebetter$ and prove the guarantees of \Cref{alg:simple} equipped with it.

\begin{theorem}[Checkpoint-and-interpolate with improved wedge estimator]
\label{thm:ci-better-wedge}
    Let $\eps, \del \in (0, 1)$, $n, T \in \N$, and $\ell, \ell_0 \in \N$ be such that $\ell$ divides $\ell_0$ and $\ell_0$ divides $T$. Then \Cref{alg:simple} with wedge estimator
    $\wedgebetter$ (\Cref{alg:better-wedge-estim})
    is event-level $(\eps, \del)$-edge-DP and is $\alpha$-accurate for $\TriCount$,
    where
    \[
        \alpha = \tilde O_{\eps, \del}\left(n\sqrt{T/\ell} + \sqrt{\ell \cdot \min\{\ell_0, n^2\}} + \sqrt{\ell n T/\ell_0} + \ell\right).
    \]
\end{theorem}

For
the remainder of the section, we divide the stream into \emph{epochs} of $\ell_0$ updates where $s_0$ denotes the start of each epoch, and each epoch into blocks of $\ell$ updates, with $s$ denoting the checkpoint (the start of the block).

To motivate the improved wedge estimator $\wedgebetter$, recall from \Cref{sec:simple-wedge-estimator} that
the dominant error term is $E_{AZ} = \inn{A_s Z_s + Z_s A_s, D_t}$, which sums over triangles with one $Z_s$-side, one $D_t$-side, and one $A_s$-side. Since $A_s$ contains the whole graph at timestep $s$ which has up to $\min\{\frac{n^2}{2}, T\}$ edges and $D_t$ contains at most $\ell$ edges, the term $E_{AZ}$ gives the error $\sqrt{\ell \cdot \min \{T, n^2\}}$ in \Cref{thm:ci-simple-wedge}.

To reduce error from the $E_{AZ}$ term,
the improved wedge estimator $\wedgebetter$ (\Cref{alg:better-wedge-estim}) uses a noisy \emph{reference} snapshot $\coarseA_{s_0} \approx A_{s_0}$ at the start $s_0$ of each \emph{epoch} of $\ell_0$ updates, where $\ell_0$ is a multiple of $\ell$.
If we could subtract $\inn{\coarseA_{s_0} Z_s + Z_s \coarseA_{s_0}, D_t}$ from $E_{AZ}$, then $A_s$ would be replaced with $A_s - \coarseA_{s_0}$, which, up to the noise in $\coarseA_{s_0}$, consists only of the at most $\ell_0$ updates in the current epoch, giving the error $\sqrt{\ell \cdot \min \{\ell_0, n^2\}}$. However, we cannot compute $\coarseA_{s_0} Z_s + Z_s \coarseA_{s_0}$ directly, since $Z_s$ is secret. Instead, we write it as $(\coarseA_{s_0} \tA_s + \tA_s \coarseA_{s_0}) - (\coarseA_{s_0} A_s + A_s \coarseA_{s_0})$, where the first term is post-processing of released matrices and the second term is estimated privately by a tree mechanism (\Cref{lem:tree-mech}). Subtracting the resulting estimate from the simple estimate $\tA_s^2$ gives the improved wedge estimate $W_s$ of $\wedgebetter$.

\begin{algorithm}[!htbp]
\caption{Improved wedge estimator $\wedgebetter$}
\label{alg:better-wedge-estim}
\begin{algorithmic}[1]
\Statex \textbf{Parameters:} Privacy parameters $\eps_W, \del_W \in (0,1)$; $n, T \in \mathbb{N}$; checkpoint length $\ell \in \N$ and epoch length $\ell_0 \in \N$, where $\ell$ divides $\ell_0$ and $\ell_0$ divides $T$.
\Statex \textbf{Input:} Dynamic graph sequence $\mathbf G = (G_1, \ldots, G_T)$ on $[n]$, with adjacency matrices $A_t$; snapshots $(\tA_s)_s$ at the start $s$ of each checkpoint.
\Statex \textbf{Output:} At the start $s$ of each checkpoint, a wedge estimate $W_s$ of $A_s^2$.
\State Let $\tau$ be as in \Cref{lem:noisy-adj} for privacy parameters $(\frac{\eps_W}{2}, \frac{\del_W}{2})$.
\State Let $\sigma_L = \tau c_{\eps_W/4,\, \del_W/4}\sqrt{2n(T/\ell_0 + 36\log^2 T)}$ and $\tau_L = 2n\tau + \sigma_L\sqrt{2\ln(200Tn^2)}$.
\State Start independent instances $\mechadj^{\coarseA}$ of \Cref{lem:noisy-adj} with privacy parameters $(\frac{\eps_W}{2}, \frac{\del_W}{2})$, and $\treemech_L$ of \Cref{lem:tree-mech} with parameters $(\frac{\eps_W}{4}, \frac{\del_W}{4}, T, 2\tau\sqrt{2n})$.
\For{each checkpoint start $s = 0, \,\ell,\, 2\ell,\, \ldots,\, T - \ell$}
\State Let $s_0 \gets \ell_0 \lfloor s/\ell_0 \rfloor$.
\If{$s = s_0$} \Comment{\commentstyle{Start of a new epoch.}}
\State $\coarseA_{s_0} \gets \mechadj^{\coarseA}(\mathbf G[1:s_0])$ (or $\coarseA_{s_0} \gets 0$ if $s_0 = 0$).
\Comment{\commentstyle{$\coarseA_{s_0}$ estimates $A_{s_0}$.}}
\State $\Lh^0 \gets (\coarseA_{s_0} A_{s_0} + A_{s_0}\coarseA_{s_0}) + \cN\big(0,\, c_{\eps_W/4,\, \del_W/4}^2 \tfrac{2n\tau^2 T}{\ell_0} I\big)$.
\EndIf
\State $\Lh_s \gets \clip_{\tau_L}\big(\Lh^0 + \treemech_L(s_0, s)\big)$. \label{line:lhat} \Comment{\commentstyle{$\Lh_s$ estimates $\coarseA_{s_0}A_s + A_s\coarseA_{s_0}$.}}
\State \textbf{Output} $W_s \gets \tA_s^2 - ((\coarseA_{s_0}\tA_s + \tA_s\coarseA_{s_0}) - \Lh_s)$.
\State For each $t \in (s, s+\ell]$, feed $L_t = \coarseA_{s_0} X_t + X_t \coarseA_{s_0}$ to $\treemech_L$, where $X_t = A_t - A_{t-1}$.
\EndFor
\end{algorithmic}
\end{algorithm}

In \Cref{alg:better-wedge-estim}, for $\tau > 0$ and a matrix $X$, $\clip_\tau(X)$ denotes the matrix obtained by clipping every entry of $X$ to the interval $[-\tau, \tau]$.
We now establish the guarantees of $\wedgebetter$ (\Cref{alg:better-wedge-estim}).

\begin{lemma}[Improved wedge estimator]
\label{lem:better-wedge-estim}
Let $\cdp$ be as in \Cref{alg:simple}, and let $\bar\sigma = 6 \cdp \log T$, let $(\eps_W, \del_W) = (\frac{2\eps}{5}, \frac{2\del}{5})$, and let $\tau$, $\sigma_L$, and $\tau_L$ be as in \Cref{alg:better-wedge-estim}.
Then the improved wedge estimator $\wedgebetter$ of \Cref{alg:better-wedge-estim}
is a wedge estimator with privacy parameters $(\frac{2\eps}{5}, \frac{2\del}{5})$, output bound $\wedgeoutputbd_W = 3n \tau^2 + \tau_L$, and error bound $\wedgeerr_W$, where
\[
    \wedgeerr_W
    =
    O\left(\log T \cdot \left(\bar\sigma \sqrt{\ell \cdot \min \{\ell_0, n^2\}} + \bar\sigma^2 \sqrt{n \ell} + \sigma_L \sqrt{\ell}\right)\right).
\]
\end{lemma}

We defer the proof of \Cref{lem:better-wedge-estim} to \Cref{sec:deferred-better-wedge}. We now prove \Cref{thm:ci-better-wedge}.

\begin{proof}[Proof of \Cref{thm:ci-better-wedge}]
By \Cref{thm:checkpoint-and-interpolate,lem:better-wedge-estim}, we get that \Cref{alg:simple} with $\wedgebetter$ is event-level $(\eps, \del)$-edge-DP and is $\alpha$-accurate {for $\TriCount$}
with
\begin{align*}
\alpha
&= \tilde O_{\eps, \del} \left( n \sqrt{T/\ell} + \Delta + \ell + \wedgeerr_W\right)\\
&= \tilde O_{\eps, \del} \left(n \sqrt{T/\ell} + (n + \tau_L + \ell) + \ell + \left(\sqrt{\ell \cdot \min\{n^2, \ell_0\}} + \sqrt{n \ell} + \sigma_L \sqrt{\ell} \right)\right),
\end{align*}
where we use $\Delta = 2 \wedgeoutputbd_W + 6 n \tau + 4 \ell \tau$, along with $\wedgeerr_W$ and $\wedgeoutputbd_W$ as in \Cref{lem:better-wedge-estim}, and that $\cdp, \bar\sigma, \tau$ are polylogarithmic in $n, T, 1/\del$ and polynomial in $1/\eps$. Using $\sigma_L = \tilde O_{\eps, \del}(\sqrt{nT/\ell_0})$ and $\tau_L = \tilde O_{\eps, \del}(n + \sqrt{nT/\ell_0})$, this becomes
\(
\alpha = \tilde O_{\eps, \del}
\left(n \sqrt{T/\ell} + \sqrt{\ell \cdot \min \{n^2, \ell_0\}} + \sqrt{\ell n T/\ell_0} + \ell\right).
\)
\end{proof}

\subsection{Algorithms for Short and Long Streams}
\label{sec:other-algs}

In this section we
present algorithms achieving optimal error guarantees for the regimes $T\leq n$ and $T\geq n^4$. The first algorithm is due to~\cite{RaskhodnikovaS25} and follows immediately from an application of the tree mechanism.
The second algorithm is new and follows from our earlier observation that, under event-level privacy, the noisy adjacency matrix can be released at every timestep via the tree mechanism with only $\polylog(n,T)$ noise per entry (\Cref{lem:noisy-adj}). Outputting the triangle count of this noisy adjacency matrix thus gives error $\wt O(n^2)$.
We defer its proof to \cref{sec:deferred-event-level}.

\begin{lemma}[\cite{RaskhodnikovaS25}]
\label{lem:baseline-tm-on-tri}
Let $\eps, \del \in (0, 1)$. There is an event-level $(\eps, \del)$-edge-DP algorithm
that
is $\alpha$-accurate for $\TriCount$  with $\alpha = \widetilde O_{\eps, \del}(T)$.
\end{lemma}

\begin{lemma}
\label{lem:baseline-tm-on-edges}
Let $\eps, \del \in (0, 1)$. There is an event-level $(\eps, \del)$-edge-DP algorithm that is $\alpha$-accurate for $\TriCount$ with $\alpha = \tilde O_{\eps, \del}(n^2)$.
\end{lemma}

\subsection{Proof of \texorpdfstring{\cref{thm:event-level-ub}}{Event-Level Error Guarantees}
}
\label{sec:pf-event-ub}

\begin{proof}[Proof of \Cref{thm:event-level-ub}]

Assume that $T$ is a power of $2$ (padding the stream if necessary), and round the parameters $\ell$ and $\ell_0$ to powers of $2$, so that $\ell$ divides $\ell_0$ and $\ell_0$ divides $T$.
We choose the algorithm based on the values of $n$ and $T$:
\begin{itemize}
    \item If $T \leq n$: Run the algorithm of \Cref{lem:baseline-tm-on-tri}, which is $\alpha$-accurate with $\alpha = \tilde O_{\eps, \del}(T)$.

    \item If $n \leq T \leq n^3$: Run \Cref{alg:simple} with the improved wedge estimator $\wedgebetter$, with $\ell_0 = \sqrt{Tn}$ and $\ell = T^{1/4} n^{3/4}$. Note that $n \sqrt{T/\ell} = \sqrt{\ell \ell_0} = \sqrt{\ell nT/\ell_0} = T^{3/8} n^{5/8}$, and $\ell \leq T^{3/8} n^{5/8}$ since $n \leq T$. So, by \Cref{thm:ci-better-wedge}, this is $\alpha$-accurate with $\alpha = \tilde O_{\eps, \del}(T^{3/8} n^{5/8})$.

    \item If $n^3 \leq T \leq n^4$: Run \Cref{alg:simple} with the simple wedge estimator $\wedgesimple$ and $\ell = \sqrt{T}$. By \Cref{thm:ci-simple-wedge}, it is $\alpha$-accurate with $\alpha = \tilde O_{\eps, \del}(n T^{1/4} + \sqrt{n^2 \sqrt{T}} + \sqrt{T}) = \tilde O_{\eps, \del}(n T^{1/4})$, where we used $\sqrt{T} \leq n T^{1/4}$ since $T \leq n^4$.

    \item If $T \geq n^4$: Run the algorithm of \Cref{lem:baseline-tm-on-edges}, which is $\alpha$-accurate with $\alpha = \tilde O_{\eps, \del}(n^2)$.
\end{itemize}
In each case, the error attains the minimum in the theorem. Indeed, when $T \leq n$ the minimum is $T$, when $n \leq T \leq n^3$ it is $T^{3/8} n^{5/8}$, when $n^3 \leq T \leq n^4$ it is $T^{1/4} n$, and when $T \geq n^4$ it is $n^2$.

{For the running time,
the tree mechanisms in $\mechadj$ and $\treemech_L$ add updates to $O(\log T)$ partial sums, can sample an $n \times n$ Gaussian matrix,\footnote{Here, we assume that sampling from a one-dimensional Gaussian distribution is a constant-time operation.} and output a sum of $O(\log T)$ matrices, which takes $O(n^2 \log T)$ time per timestep. All matrix multiplications and computations of $\tri$ take $O(n^\omega)$ time, where $\omega$ is the matrix multiplication constant. So, all cases run in time $O(n^\omega + n^2 \log T)$ per timestep.}
\end{proof}

\section{Event-Level Lower Bound}\label{sec:lower}

In this section, we prove the following lower bound.

\begin{theorem}\label{thm:lower}
Let $\eps\in(0,1]$ and $\delta,\beta\in[0, \frac{1}{10}]$. For all sufficiently large $n$ and $T$, every $(\alpha,\beta)$-accurate and event-level $(\eps,\delta)$-edge-DP continual release algorithm for triangle counting on streams of length $T$ on $n$ vertices  has additive error $\alpha=\Omega(\min\{T,\ T^{3/8}n^{5/8},\ T^{1/4}n,\ n^2\})$.
\end{theorem}

We prove this theorem by giving a new reconstruction attack on static datasets, simplifying and generalizing the outer-product query attack in \cite{EdenLRS25}.

\subsection{Reconstruction Attack via Hadamard Queries}

Our reconstruction attack uses a new family of outer-product queries constructed from Hadamard matrices. {Throughout this section, $y$ denotes a fixed dataset and $Y$ a uniformly random one.}
Let $p$ be a power of two, and let $H_p$ be the Hadamard matrix \cite{Sylvester67} of order $p$, defined by $H_1=(1)$ and $H_{2p}=\begin{pmatrix}H_p&H_p\\H_p&-H_p\end{pmatrix}$. It has entries in $\{-1,1\}$ and satisfies $H_pH_p^\top=pI_p$, where $I_p$ is the $p\times p$ identity matrix, and $H_p^\top$ denotes the transpose of $H_p$. For a row $h$ of $H_p$, let $h^+,h^-\in\{0,1\}^p$ be the indicator vectors of the coordinates where $h$ equals $+1$ and $-1$, respectively, so that $h=h^+-h^-$. We call these $2p$ vectors the \emph{masks} of $H_p$.

\begin{definition}[Hadamard Mask Query problem]
Let $p$ and $q$ be powers of two.
The \emph{Hadamard Mask Query problem} with parameters $p$ and $q$, denoted $\hmq(p,q)$,
is to answer, given a matrix $y\in\{0,1\}^{p\times q}$, all queries
$\displaystyle a^\top yb=\sum_{i\in[p]}\sum_{j\in[q]} a_ib_j y_{ij}$ {for every mask $a$ of $H_p$ and every mask $b$ of $H_q$.}
In other words, the answer to the problem is a sequence of $4pq$ numbers, each providing an approximation to $a^\top yb$ for a different pair of masks $(a,b)$.

(Privacy.)
For the purposes of defining differential privacy for this problem, two $p\times q$ input matrices are neighboring if they differ in one entry.

(Accuracy.)
An algorithm for $\hmq(p,q)$ is \emph{$(\alpha,\beta)$-accurate} if, for every input $y$, with probability at least $1-\beta$, all its query answers simultaneously have additive error at most $\alpha$.
\end{definition}

\begin{lemma}[Error lower bound for $\hmq$]\label{lem:hadamard}
Let $p$ and $q$ be powers of two. Let $\eps\in(0,1]$ and
$\delta,\beta\in[0,\frac{1}{10}]$. Every $(\eps,\delta)$-DP and $(\alpha,\beta)$-accurate algorithm $\cA$ for the
Hadamard Mask Query problem $\hmq(p,q)$ has {additive} error $\alpha\ge\frac{\sqrt{pq}}{25}$.
\end{lemma}

\begin{proof}

\textit{(Accurate answers reveal $y$.)} {} Fix a private dataset $y\in\{0,1\}^{p\times q}$, and consider a run of algorithm $\cA$
that {obtains}
answers with additive error at most $\alpha$ to all $4pq$ queries. We first show how to use these answers to get an accurate estimate $\hat z$ of the $p\times q$ matrix $z=H_pyH_q^\top,$
then use $\hat z$ to obtain a matrix
${\hat y}\in\R^{p\times q}$
that is close to the input dataset $y$ in the Frobenius norm, and finally round $\hat y$ to
a dataset $\tilde y\in\{0,1\}^{p\times q}$ that differs from
$y$ in $O(\alpha^2)$ entries.

We start by using the query answers produced by $\cA$ to obtain an estimate $\hat z$ that approximates $z$ with small error in the Frobenius norm.
Let $g$ be a row of $H_p$ and $h$ a row of $H_q$. Since $g=g^+-g^-$ and $h=h^+-h^-$,
\begin{align}\label{eq:combining-four-queries}
g^\top yh=(g^+)^\top yh^+-(g^+)^\top yh^--(g^-)^\top yh^++(g^-)^\top yh^-.
\end{align}
Observe that the right-hand side of \eqref{eq:combining-four-queries} is a linear combination of four $\hmq(p,q)$ queries.
The same linear combination of the algorithm's answers to these queries gives an estimate of $g^\top yh$ with error at most $4\alpha$. We obtain each entry of $\hat z$ by performing this operation for the corresponding pair of rows of $H_p$ and $H_q$. Since each entry of $\hat z$ differs from the corresponding entry of $z=H_pyH_q^\top$ by at most $4\alpha$, we get that
\begin{align}\label{eq:F-bound}
\norm{\hat z-z}_F
\leq\sqrt{(4\alpha)^2pq}
= 4\alpha\sqrt{pq}.
\end{align}

Next we use $\hat z$ to obtain a real-valued $p\times q$ matrix $\hat y$ that approximates the input dataset $y$ with small error in the Frobenius norm.
Since $z=H_pyH_q^\top$ and since, for every $p$, the inverse of the Hadamard matrix $H_p$ is $H_p^\top/p$, we get
\[
\frac{H_p^\top z H_q}{pq}
= \frac{H_p^\top (H_p \,y\,H_q^\top) H_q}{pq}
= \left(\frac{H_p^\top}p H_p\right) y
\left(\frac{H_q^\top}q H_q\right)
= I_p \,y\, I_q
= y.
\]
Let $\displaystyle\hat y=\frac{H_p^\top\hat zH_q}{pq}$. Then
$\displaystyle\hat y-y
=\frac{H_p^\top(\hat z-z)H_q}{pq}
=\frac1{\sqrt{pq}}\frac{H_p^\top}{\sqrt p}(\hat z-z)\frac{H_q}{\sqrt q}$
.
By the orthogonal invariance of the Frobenius norm (i.e., $\|QAP\|_F = \|A\|_F$ for appropriately-sized orthogonal matrices $Q, P$),
since $H_p/\sqrt p$ and $H_q/\sqrt q$ are orthogonal matrices,
\[
    \norm{\hat y-y}_F
    = \frac1{\sqrt{pq}}\left\|\frac{H_p^\top}{\sqrt p}(\hat z-z)\frac{H_q}{\sqrt q}\right\|_F
    = \frac{\norm{\hat z-z}_F}{\sqrt{pq}}\le4\alpha,
\]
where the last inequality uses \eqref{eq:F-bound}.
Now we obtain a {\em reconstruction} $\tilde y\in\{0,1\}^{p\times q}$ of the dataset $y$  by rounding each entry of $\hat y$ to the nearest bit. We call an entry $(i,j)\in[p]\times[q]$ {\em incorrectly rounded} if $\tilde y_{ij}\neq y_{ij}$. For each such entry, $|\hat y_{ij}-y_{ij}|\ge \frac12$, and hence $(\hat y_{ij}-y_{ij})^2\ge \frac14$.
Since
\[
    \norm{\hat y-y}_F^2
    = \sum_{i\in[p]}\sum_{j\in[q]}(\hat y_{ij}-y_{ij})^2
    \leq 16\alpha^2,
\]
the number of incorrectly rounded entries is at most
$
4\norm{\hat y-y}_F^2
\le 64\alpha^2.
$
Thus, reconstruction $\tilde y$ differs from the input dataset $y$ in at most $64\alpha^2$ entries.

\textit{(Private algorithms cannot reveal $y$.)} Let $\cB$ be an $(\eps,\delta)$-DP algorithm with input and output in $\{0,1\}^{p\times q}$, where neighbors (for defining DP) are matrices that differ in one entry. Consider running $\cB$ on a uniformly random input $Y\in\{0,1\}^{p\times q}$. The number of entries on which $\cB(Y)$ and $Y$ differ is captured by the entry-wise $L_1$ norm between the two matrices.

We claim that the expectation of $\|\cB(Y)-Y\|_1$, taken over the coins of $\cB$ and the choice of $Y$,
is at least $\frac{1-\delta}{1+e^\eps}pq$.
Fix a pair $(i,j)\in[p]\times[q]$ and a matrix $y\in\{0,1\}^{p\times q}$. For $b\in\{0,1\}$, let $y^b$ be a matrix in $\{0,1\}^{p\times q}$ with $y^b_{ij}=b$ and all other entries as in $y$, and let $p_b=\Pr[\mathcal B(y^b)_{ij}\neq b]$. By privacy, $1-p_0=\Pr[\mathcal B(y^0)_{ij}=0]\le e^\eps\Pr[\mathcal B(y^1)_{ij}=0]+\delta=e^\eps p_1+\delta$, and symmetrically $1-p_1\le e^\eps p_0+\delta$. Adding the two inequalities gives
$2-(p_0+p_1)\leq e^\eps(p_0+p_1) +2\delta$,
and hence
$\frac{p_0+p_1}2\ge\frac{1-\delta}{1+e^\eps}$. The left-hand side is the probability that $\cB(Y)_{ij}\neq Y_{ij}$,
conditioned on $Y$ being equal to $y$ in all entries other than $(i,j)$. By the law of total probability, $\Pr[\cB(Y)_{ij}\neq Y_{ij}]\ge\frac{1-\delta}{1+e^\eps}$. Summing over all entries, we get
\begin{align}\label{eq:expected-number-of-errors}
    \E\Big[\|\mathcal B(Y)-Y\|_1\Big]=\sum_{i\in[p]}\sum_{j\in[q]}
\Pr\big[\cB(Y)_{ij}\neq Y_{ij}\big]
\geq \frac{1-\delta}{1+e^\eps}pq,
\end{align}
which proves the claim.

\textit{(Combining.)} Define $\mathcal B$ to run $\cA$ and then obtain a reconstruction $\tilde y$ as in the first part. Then $\mathcal B$ is DP by postprocessing. It errs in at most $64\alpha^2$ entries when $\cA$ is accurate (i.e., has error at most $\alpha$ on all queries) and in at most $pq$ entries otherwise, so its expected number of errors (on every input $y$ and hence on a uniformly random input $Y$) is at most $64\alpha^2+\beta pq$. Therefore,
\eqref{eq:expected-number-of-errors} implies
$64\alpha^2\ge pq\big(\frac{1-\delta}{1+e^\eps}-\beta\big)\ge pq\big(\frac{0.9}{1+e}-0.1\big)\ge0.14\,pq$, which gives $\alpha\ge\sqrt{pq}/25$.
\end{proof}

\subsection{Reduction to Triangle Counting}\label{sec:reduction-to-triangle-counting}
Next we present our reduction that  embeds outer-product queries into triangle counting while exploiting the different mask sizes to reduce the number of edge updates, enabling optimal lower bounds. Our reduction has three parameters: the mask sizes $p$ and $q$ and the size $w$ of an auxiliary vertex set.
{The latter parameter controls the number of triangles} contributed by each
dataset entry  with $y_{ij}=1$ selected by the masks.
Specifically, when a specific outer-product query is embedded in the current graph, the number of triangles in it is $w$ times the answer to the query. The parameters $p,q$, and $w$ are set in \Cref{sec:event-level-lb-param-selection}.

\begin{figure}[t]
\centering
\begin{tikzpicture}[
  x=0.06\linewidth,
  y=0.85cm,
  vtx/.style={circle,fill=black,inner sep=2.2pt},
  data/.style={red,line width=0.9pt},
  mask/.style={blue,line width=0.9pt,
               dash pattern=on 4pt off 3pt},
  every node/.style={font=\large}
]

\foreach \i in {1,...,8}
  \coordinate (u\i) at ({0.25+1.2*(\i-1)},3.2);

\foreach \j in {1,...,4}
  \coordinate (v\j) at ({2.8*(\j-1)},0);

\coordinate (w1) at (10.5,1.7);
\coordinate (w2) at (10.5,0.7);

\draw[data] (u1)--(v2);
\draw[data] (u1)--(v3);
\draw[data] (u2)--(v1);
\draw[data] (u3)--(v3);
\draw[data] (u8)--(v2);
\draw[data] (u8)--(v4);

\foreach \k in {1,2} {
  \foreach \i in {1,4,5,8}
    \draw[mask] (u\i)--(w\k);
  \foreach \j in {2,3}
    \draw[mask] (v\j)--(w\k);
}

\foreach \i in {1,...,8}
  \node[vtx] at (u\i) {};
\foreach \name in {v1,v2,v3,v4,w1,w2}
  \node[vtx] at (\name) {};

\node[above=5pt] at (u1) {$u_1$};
\node[above=5pt] at (u8) {$u_p$};

\node[below=5pt] at (v1) {$v_1$};
\node[below=5pt] at (v2) {$v_2$};
\node[below=5pt] at (v3) {$v_3$};
\node[below=5pt] at (v4) {$v_q$};

\node[left=32pt, above=5pt, font=\Large] at (u1) {$U$};
\node[left=12pt, font=\Large] at (v1) {$V$};
\node[right=12pt, below=2pt, font=\Large] at (10.6,2.3) {$W$};

\end{tikzpicture}
{}
\caption{The graph encoding a query $a^\top yb$, shown for
$p=8$ and $q=4$, with $a$ selecting $\{u_1,u_4,u_5,u_8\}$
and $b$ selecting $\{v_2,v_3\}$.
Solid red edges encode the input matrix $y$: the edge $u_iv_j$
is present iff $y_{ij}=1$. These edges are fixed
throughout the stream. Dashed blue edges join all vertices of $W$
to the vertices selected by $a$ and $b$.
Each red edge whose endpoints are both selected forms one triangle
with each vertex of $W$, so the number of triangles is
$|W|\cdot a^\top yb$.}
\label{fig:gadget}
\end{figure}
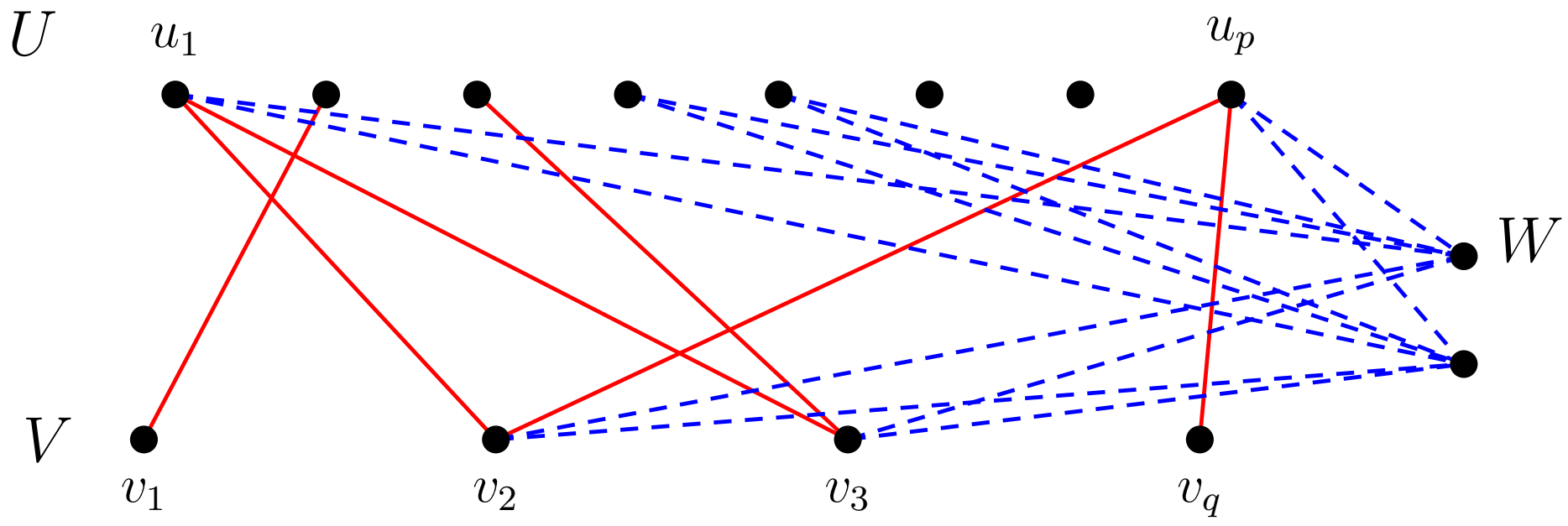

\begin{lemma}\label{lem:reduction}
Let $p,q$ be powers of two and $w\in\mathbb N$ with $p+q+w\le n$ and {$pq+8(pq^2 + p^2)w \leq T$.}
Suppose $\cA_\triangle$ is an event-level $(\eps,\delta)$-edge-DP, $(\alpha,\beta)$-accurate continual release algorithm for triangle counting on streams of length $T$ on $n$ vertices. Then there is an $(\eps,\delta)$-DP, $(\frac\alpha w,\beta)$-accurate algorithm $\cA$ for
$\hmq(p,q)$.
\end{lemma}
\begin{proof}
Given a dataset $y\in\{0,1\}^{p\times q}$, algorithm $\cA$ constructs a stream on the vertex sets $U=\{u_1,\dots,u_p\}$, $V=\{v_1,\dots,v_q\}$, and $W$ with $|W|=w$, together with $n-p-q-w$ isolated vertices and records the output of $\cA_\triangle$ at specified time steps to obtain answers to Hadamard mask queries. Recall that there are $2p$ masks for the Hadamard matrix $H_p$, two for each row. We say a vertex with an index $i$ (e.g., $u_i$ or $v_i$) is {\em selected} by a mask $a$ iff $a_i=1$.
\begin{enumerate}[leftmargin=*]
\item In the first $pq$ updates, for each pair $(i,j)\in[p]\times[q]$, insert $u_iv_j$ if $y_{ij}=1$, and perform a no-op otherwise. These edges are never updated again.
\item For each mask $a$ of $H_p$:
\begin{enumerate}
\item insert all edges between $W$ and the vertices of $U$ selected by $a$;
\item for each mask $b$ of $H_q$: insert all edges between $W$ and the vertices of $V$ selected by $b$; record the output of $\cA_\triangle$ divided by $w$ as the answer to $a^\top yb$; and delete the edges just inserted;
\item delete the edges inserted in Step (a).
\end{enumerate}
\item Pad the stream with no-ops to length $T$.
\end{enumerate}

The stream is valid, and it has length at most $pq+2p(2pw+2q\cdot2qw)\le pq+8(pq^2+p^2)w\le T$. Only Step~1 depends on $y$, and it is followed by a fixed sequence of updates. So changing one entry of $y$ replaces one update in Step~1 with a no-op, or vice versa, and the resulting streams are neighbors. Algorithm $\cA$ is $(\eps,\delta)$-DP because it runs an $(\eps,\delta)$-DP algorithm $\cA_\triangle$ and postprocesses its output.

At each recorded time, the graph is tripartite with parts $U$, $V$,
and $W$, as illustrated in \cref{fig:gadget}, so every triangle
has one vertex in each part.
 Each triangle consists of an edge $u_iv_j$ with $y_{ij}=1$ such that $a$ selects $u_i$ and $b$ selects $v_j$, together with any vertex of $W$. So the number of triangles is $w\cdot a^\top yb$. If $\cA_\triangle$ has additive error at most $\alpha$ at all time steps, then all recorded query answers have error at most $\frac \alpha w$.
\end{proof}

\subsection{Proof of the Lower Bound}\label{sec:event-level-lb-param-selection}
\begin{proof}[Proof of \cref{thm:lower}]
By \cref{lem:hadamard,lem:reduction}, for every triangle-counting algorithm, $\alpha\ge \frac{w\sqrt{pq}}{25}$ whenever $p$ and $q$ are powers of two with $p+q+w\le n$ and $pq+8(pq^2+p^2)w\le T$. We choose the parameters according to the following table, where $\kappa>0$ is a sufficiently small constant:
\begin{center}
\renewcommand{\arraystretch}{1.25}
\begin{tabular}{@{}lllll@{}}
\toprule
Range & $p$ & $q$ & $w$ & $w\sqrt{pq}$\\
\midrule
$T\le n$
& $1$
& $1$
& $\kappa T$
& $\Theta(T)$\\
$n\le T\le n^3$
& $\kappa\sqrt{T/n}$
& $\sqrt p$
& $\kappa n$
& $\Theta(T^{3/8}n^{5/8})$\\
$n^3\le T\le n^4$
& $\kappa n$
& $\kappa\sqrt T/n$
& $\kappa n$
& $\Theta(T^{1/4}n)$\\
$T\ge n^4$
& $\kappa n$
& $\kappa n$
& $\kappa n$
& $\Theta(n^2)$\\
\bottomrule
\end{tabular}
\end{center}
In the second row, round $p$ down to a power of four, keeping it at
least $1$, and then set $q=\sqrt p$. In all other rows, round $p$
and $q$ down to powers of two, again keeping them at least $1$.
In every row, round $w$ down to an integer. For fixed $\kappa$,
these rounding conventions affect $w\sqrt{pq}$ by at most a constant
factor, so the last column remains valid.

We verify the constraints for sufficiently large $n$ and $T$.
In the first row, and in the second row when $p=1$, we have
$p=q=1$ and $w\le\kappa\min\{n,T\}$. Hence,
\[
p+q+w\le 2+\kappa n\le n,
\qquad
pq+8(pq^2+p^2)w\le 1+16\kappa T\le T.
\]
In all remaining cases, each of $p,q,w$ is at most $\kappa n$,
so the vertex constraint follows from
$p+q+w\le3\kappa n\le n$. It remains to check the stream-length
constraint in these cases.
In the second row with $p>1$, we have $q=\sqrt p$ and
$p\le\kappa\sqrt{T/n}$. Using $p^{3/2}\le p^2$, we obtain
\[
pq+8(pq^2+p^2)w
=p^{3/2}+16p^2w
\le \kappa^2\frac{T}{n}+16\kappa^3T
\le (\kappa^2+16\kappa^3)T
\le T.
\]
In the third row, $n^3\le T$, and therefore
\[
pq+8(pq^2+p^2)w
\le \kappa^2\sqrt T+8(\kappa^4T+\kappa^3n^3)
\le (\kappa^2+8\kappa^4+8\kappa^3)T
\le T.
\]
Finally, in the fourth row, $T\ge n^4$, so
\[
pq+8(pq^2+p^2)w
\le \kappa^2n^2+8(\kappa^4n^4+\kappa^3n^3)
\le (\kappa^2+8\kappa^4+8\kappa^3)n^4
\le T.\qedhere
\]
\end{proof}

\section{Item-Level Algorithms}\label{sec:item}
In this section, we prove the following theorem, giving
{tight}
upper bounds for  item-level edge-differentially private triangle counting in the fully dynamic continual release model. This matches the lower bounds of Raskhodnikova and Steiner \cite{RaskhodnikovaS25} up to logarithmic factors (for $\epsilon = \Omega(1/T)$), giving optimal bounds for both pure ($\delta = 0$) and approximate ($\delta > 0$) differential privacy.

\begin{theorem}\label{thm:upper-item}
For all $\eps\in(0,1)$, $\delta \in [0,1/2)$ and sufficiently large $n,T\in\mathbb N$, there is an
item-level $(\eps,\delta)$-edge-DP continual release algorithm for triangle counting on graphs with $n$ vertices, that is
$\alpha$-accurate on all streams of length $T$, where:
$$\alpha=
\begin{cases}
\displaystyle
\Ot\!\left(
    \min\left\{
        \frac{T^{7/6}
            \left(\log\frac{1}{\delta}\right)^{1/6}}
            {\eps^{1/3}},\,
        \frac{T^{1/3}n
            \left(\log\frac{1}{\delta}\right)^{1/3}}
            {\eps^{2/3}},\,
        n^3
    \right\}
\right),
& \text{ if } \delta\in(0,1/2),\\[12pt]
\displaystyle
\Ot\!\left(
    \min\left\{
        \frac{T^{5/4}}{\eps^{1/4}},\,
        n\sqrt{\frac{T}{\eps}},\,
        n^3
    \right\}
\right),
& \text{ if } \delta=0.
\end{cases}$$
Moreover, this algorithm runs in amortized expected time $\widetilde{O}(\min\{n,T\} + \log n + T^{1/3})$.
\end{theorem}

There are three terms in our upper bounds, each corresponding to a different algorithm. The third term is immediate: an algorithm that outputs \(0\) at every time step incurs error at most \(O(n^3)\). The second term follows from a standard periodic recomputation algorithm, which privately computes the triangle count at regularly spaced checkpoints and releases the most recently computed value between checkpoints \cite{ChanSS11,JainRSS23,RaskhodnikovaS25}. Our main contribution is a new algorithm achieving the error bound corresponding to the first term.

Our approach is to replace the exact triangle count with proxy statistics that have substantially lower sensitivity while remaining sufficiently close to the true triangle count. Applying periodic recomputation to these proxy statistics allows us to reduce the privacy cost of each checkpoint, at the expense of introducing some approximation error. By carefully balancing the approximation error, drift, and privacy noise, we obtain the error bounds in \Cref{thm:upper-item}.

\paragraph{Organization of the section.}
In \Cref{sec:proxy}, we define two proxy statistics for the triangle count. In \Cref{sec:recompute}, we show that periodic recomputation with either proxy achieves the error bounds in \Cref{thm:upper-item}.
Finally, in \Cref{sec:itemeff}, we show how to implement the algorithm with the explicit proxy to achieve the running time stated in \Cref{thm:upper-item}.

\subsection{Two Proxy Statistics}\label{sec:proxy}

We present two proxy statistics that we use to get the bounds in \Cref{thm:upper-item}. They offer different
tradeoffs between computational efficiency and approximation accuracy.

For a graph $G$, let $\mathcal T(G)$ denote the set of triangles
in $G$. For a parameter $D>0$ to be chosen later, define the
following proxy statistic for the triangle count:
\begin{align}\label{eq:lp}
F_D(G)=
\max\left\{
\sum_{\tau\in\mathcal T(G)}x_\tau:
\begin{array}{ll}
0\le x_\tau\le1
    &\forall\tau\in\mathcal T(G),\\[2pt]
\displaystyle\sum_{\tau\ni e}x_\tau\le D
    &\forall e\in E(G)
\end{array}
\right\}.
\end{align}
To motivate this
definition, consider
deleting an edge
$e$
from
a graph $G$. Let $\mathcal T_e(G)$ be the set of triangles
containing $e$.
Since
$
{|\cT(G)| - |\cT(G \setminus e)|}
=\sum_{\tau\in\mathcal T_e(G)}1,
$
the high sensitivity of the triangle count
arises from the
potentially large number of triangles containing a single edge. The idea is to reduce this sensitivity by allowing each triangle
$\tau$ to contribute a fractional weight $x_\tau\in[0,1]$ instead of 1. The contribution of triangles containing an edge $e$
is then $\sum_{\tau\in\mathcal T_e(G)}x_\tau$. The constraints of the LP make sure that this contribution is at most $D$.

Of course, assigning fractional weights may cause the resulting
statistic to underestimate the true triangle count. We therefore
choose the weights to maximize their sum, subject to the
constraints above. This gives the linear program defining
$F_D(G)$.

One drawback of the
proxy $F_D(G)$ in \eqref{eq:lp}
is that periodically recomputing it requires solving a linear program at each checkpoint. Our second proxy is easier to compute, but achieves similar
sensitivity and approximation guarantees. It
directly constructs a feasible solution to the LP in \eqref{eq:lp}.

For each triangle $\tau \in \mathcal T(G)$, define its maximum degree $\deg(\tau)$ to be the maximum degree of the vertices in $V(\tau)$. Assign each
triangle the weight $x'_{\tau} = \min\{1,D/\deg(\tau)\}$ and define the weighted triangle count statistic as follows:
\begin{equation}\label{eq:compeffproxy}
    F'_D(G)=
\sum_{\tau\in\mathcal T(G)} x'_{\tau} =  \sum_{\tau\in\mathcal T(G)} \min\{1,D/\deg(\tau)\}.
\end{equation}

Next, we relate $F'_D$ to the LP in \eqref{eq:lp}.

\begin{lemma}[Relationship between proxies]\label{lem:proxyrel}
    For all graphs $G$:
    \begin{enumerate}
        \item For all triangles $\tau \in \mathcal T(G)$, the weights $x'_{\tau} = \min\{1,D/\deg(\tau)\}$ are a feasible solution to the LP in \eqref{eq:lp}.
        \item $F'_D(G) \leq F_D(G)$.
    \end{enumerate}
\end{lemma}
 \begin{proof}
    Item 2 follows from Item 1 since $F'_D$ is the value of the objective for an explicit choice of weights.
    For Item 1, let $N(u)$ denote the neighborhood of a node $u$. For each edge $e = \{u, v\}$,
$$
\sum_{\tau \in \mathcal T_e(G)}x'_\tau \leq |N(u) \cap N(v)| \times \frac{D}{\max\{\deg(u),\deg(v) \}}\leq D,
$$
that is, the weights $x'_{\tau}$ satisfy the constraint bounding the triangle contribution of each edge.
 \end{proof}

We next prove two key lemmas about the proxy statistics \(F_D\) and \(F'_D\): the first bounds their approximation errors relative to the triangle count while the second bounds their global sensitivities.

\begin{lemma}[Proxies approximate the triangle count]\label{lem:approxfd}
Fix a graph $G$. Let $m = |E(G)|$. Then
\[
{0 \leq |\cT(G)| - F_D(G) \leq |\cT(G)| - F_D'(G)}
\le \frac{2m^2}{D}.
\]
\end{lemma}

\begin{proof}
The first inequality hols by definition of the LP in \eqref{eq:lp}. The second inequality follows from $F'_D(G) \leq F_D(G)$ (\Cref{lem:proxyrel}). It remains to prove the third inequality.

Let $
H=\{v:\deg_G(v)>D\}$ denote the set of high degree vertices. There cannot be too many such vertices; specifically,
$|H|\le 2m/D$ because $\displaystyle D|H| \leq \sum_{v \in H} \deg_G(v) \leq \sum_{v \in V(G)} \deg_G(v) = 2m.$

The main idea is to lower bound
$F'_D(G)$ by considering a different
feasible assignment to \eqref{eq:lp} that counts all triangles
with no vertices in $H$. {Specifically, for each triangle $\tau$, set $x_\tau$ to be the indicator for $V(\tau)\cap H=\emptyset$.}
To see that this assignment is feasible, consider any edge $e$.
If either endpoint is in $H$, then every
triangle containing $e$ has
weight zero. Otherwise,
both endpoints have degree at most $D$, and hence $e$
belongs to at most $D$ triangles. In either case,
$
\sum_{\tau: e \in \tau} x_\tau\le D,
$
as required.

Observe that\footnote{The explicit assignment $x'_\tau$ can be viewed as a smoothed
version of $x_\tau$ that avoids abrupt changes in triangle
weights between neighboring graphs in which the degree of
a vertex lies on opposite sides of the threshold $D$. Smoothing reduces the sensitivity of the resulting statistic.} $x'_{\tau} \geq x_{\tau}$ for all triangles $\tau$. This is because, for all triangles with no vertices in $H$, we have $\deg(\tau) \leq D$ and hence $x'_{\tau} = \min\{1,D/\deg(\tau)\} = 1 = x_{\tau}$; for all other triangles, $x_{\tau}$ is  $0$.

Therefore, it suffices to bound the number of triangles discarded by the assignment $x_{\tau}$. Each vertex belongs to at most $m$
triangles, since triangles containing a vertex correspond
to edges between its neighbors. Hence, at most
$
|H|m\le\frac{2m^2}{D}
$ triangles contain at least one vertex in $H$.
Thus,
\[
|\mathcal T(G)|-\frac{2m^2}{D}
\le \sum_{\tau\in\mathcal T(G)}x_\tau
\le |\mathcal T(G)|.
\]
This establishes the lemma.
\end{proof}

Next, we bound the global sensitivity of our proxies. If the
triangle weights were fixed, the sensitivity bounds would follow
immediately from the LP constraints. The main subtlety for both statistics is that the triangle weights may change when an edge is inserted or deleted.

\begin{lemma}[Sensitivity of proxies]\label{lem:sensfd}
Fix an edge $e$ and a graph $G$ that does not contain $e$.
Then
\[
|F_D(G\cup\{e\})-F_D(G)|\le D, \ \text{ and } \ |F'_D(G\cup\{e\})-F'_D(G)|\le D
\]
\end{lemma}

\begin{proof}
We prove the two sensitivity bounds separately. Let $e=uv$ and $G'=G\cup\{e\}$.

First, consider the proxy statistic $F_D$.  Every feasible solution for $G$
extends to a feasible solution for $G'$ by assigning weight zero
to all new triangles and retaining all other weights. Hence,
$F_D(G')\ge F_D(G)$. Conversely, consider an optimal solution for $G'$ and set the
weights of all triangles containing $e$ to zero. By the LP constraint for $e$, their total weight is at most $D$. The remaining weights form a
feasible solution for $G$, so
$
F_D(G)\ge F_D(G')-D.
$
Combining the two inequalities gives the result.

Next, consider $F'_D$. Write
$h(d)=\min\{1,D/d\}$ for $d\ge 1$, and let
$x_\tau(G)=\min_{w\in\tau}h({\deg_G(w)}
)$ denote the
weight of triangle $\tau$.
There are two effects of inserting $e$: new triangles
are created, and the weights of existing triangles
may decrease. Every new triangle contains $e$. Since the
total triangle weight through any edge is bounded by
$D$, as argued earlier, the total contribution of new triangles is at most $D$. Next, consider the decrease in weight of existing
triangles. Only triangles containing $u$ or $v$
can be affected. Suppose $u$ initially has degree
$d\ge 1$. Since
$
0\le h(d)-h(d+1)\le \frac{D}{d(d+1)},
$
the weight of any existing triangle containing $u$
decreases by at most $D/(d(d+1))$.
As $u$ belongs to at most $\binom{d}{2}$ triangles,
the total decrease attributable to $u$ is at most
$
\binom{d}{2}\frac{D}{d(d+1)}
\le \frac D2.
$
The same argument applies to $v$, so the total
decrease in the weights of existing triangles is
at most $D$. Since $F'_D(G')$ changes by at most $D$ compared to $F'_D(G)$, the result follows.
\end{proof}

Next, we use these proxy statistics in conjunction with
periodic recomputation to obtain the bounds of
\Cref{thm:upper-item}.
While both proxies yield the same asymptotic accuracy
guarantee, they offer a tradeoff between approximation
error and computational efficiency.
The LP-based proxy $F_D$ chooses triangle weights optimally
subject to the sensitivity constraints, whereas $F'_D$
assigns weights explicitly based on vertex degrees.
Consequently, $F'_D$ may incur larger approximation error
on particular graphs, but can be computed
more efficiently{, as discussed}
in \Cref{sec:itemeff}.

\subsection{Recomputation Algorithm}\label{sec:recompute}

In this section, we give the periodic recomputation algorithm
(\Cref{alg:recomputation}) that we use with both proxy
statistics. We include the version we need for completeness, as it is now standard
\cite{JainRSS23,JainKRSS23}.
\begin{algorithm}[t]
\caption{Periodic Recomputation}
\label{alg:recomputation}
\begin{algorithmic}[1]
\Statex \textbf{Input:} Time horizon $T$, privacy parameters
$\eps,\delta$, period $\ell$, statistic $S$,
upper bound $\Delta$ on the global sensitivity of $S$,
data stream $\dstream$
\Statex \textbf{Output:} Answer vector $\answer$
\State $K \gets \lceil T/\ell \rceil$    \Comment{number of checkpoints}
\State $\eps_0 \gets
    \dfrac{\eps}{4\sqrt{2K\log(1/\delta)}}$
\State $b \gets \Delta/\eps_0$
\For{$t=1,\ldots,T$}
    \If{$t\equiv 1\pmod{\ell}$}
        \State $y \gets S(\dstream[1:t])+\mathrm{Lap}(b)$ \Comment{recomputing at checkpoint}
    \EndIf
    \State \textbf{Output} $y$
\EndFor
\end{algorithmic}
\end{algorithm}
The privacy and accuracy guarantees of this
algorithm are stated next.

\begin{theorem}[Privacy and accuracy of periodic recomputation]
\label{thm:recomputation}
Let $T\in\mathbb N$, $\eps\in(0,1)$,
$\delta,\beta\in(0,1/2)$, and $\ell\in[T]$.
Let $S$ be a graph statistic with global edge sensitivity
at most $\Delta$. Algorithm~\ref{alg:recomputation} is
{item-level $(\eps,\delta)$-edge-DP.}
Furthermore, with probability at least $1-\beta$,
the outputs $(y_t)_{t=1}^T$ satisfy
\[
\max_{t\in[T]} |y_t-S(G_t)|
\le
\Delta\ell+
\frac{4\Delta}{\eps}
\sqrt{2\left\lceil\frac{T}{\ell}\right\rceil
\log\frac1\delta}
\log\left(
\frac{\lceil T/\ell\rceil}{\beta}
\right).
\]
\end{theorem}
\begin{proof}
For the computation at a single checkpoint, the Laplace mechanism is $\eps_0$-DP (\Cref{lem:Laplacemech}). By advanced composition (\Cref{lem:advanced_composition}) and the setting of $\eps_0$, the $K$ checkpoint computations satisfy $(\eps,\delta)$-DP. All intermediate outputs are post-processing of these computations, and differential privacy is preserved under postprocessing (\Cref{lem:post-proc}).

For accuracy, a union bound over the $K$ Laplace random
variables implies that, with probability at least $1-\beta$,
the noise at every checkpoint has magnitude at most
$
\frac{\Delta}{\eps_0}\log\frac{K}{\beta}.$

Since $S$ has sensitivity at most $\Delta$, its value
changes by at most $\Delta\ell$ between consecutive
checkpoints. Combining these bounds gives the claimed
accuracy guarantee.
\end{proof}

Instantiating the recomputation algorithm with our proxy statistics $F_D$ and $F'_D$, defined in \Cref{eq:lp,eq:compeffproxy}, we get the following theorem.
\begin{theorem}\label{thm:item-proxy}
Let $T, n \in\mathbb N$, $\eps\in(0,1)$,
$\delta,\beta\in(0,1/2)$. There exists an item-level $(\eps,\delta)$-edge-DP continual release algorithm for triangle counting on $n$-vertex graphs,
that is
$\alpha$-accurate on all streams of length $T$, where
\[
\alpha=
O\left(
\frac{T^{7/6}}{\eps^{1/3}}
\left(\log^{1/6}\frac1\delta\right)
\log^{1/3} T
\right).
\]
\end{theorem}
\begin{proof}
Fix $\beta \in (0,1/2]$. We prove this theorem using the proxy statistic $F_D$, but the same proof applies for $F'_D$ as well. Apply
periodic recomputation
(Algorithm~\ref{alg:recomputation}) with statistic $S=F_D$, whose global sensitivity is at most $D$ by \Cref{lem:sensfd}. The parameter
$D$ and the recomputation period $\ell$ will be
chosen later. By \Cref{thm:recomputation}, the recomputation algorithm is item-level $(\eps,\delta)$-edge-DP.

For accuracy, since the graph starts empty and gets one update per time step, we obtain, for each time step $t$, that $|E(G_t)|\le T$ and thus
\Cref{lem:approxfd} yields
$
0\le |\mathcal T(G_t)|-F_D(G_t)
\le \frac{2T^2}{D}.
$
Combining this with
the accuracy guarantee of \Cref{thm:recomputation},
we get, with probability at least $1-\beta$,
\[
\alpha=
O\left(
\frac{T^2}{D}
+D\ell
+\frac{D}{\eps}
\sqrt{\frac{T}{\ell}\log\frac1\delta}
\log\frac{T}{\beta}
\right).
\]
We balance the three error terms by choosing
$
\ell=\Theta\left(
\left(
\frac{T\log(1/\delta)\log^2(T/\beta)}
{\eps^2}
\right)^{1/3}
\right)$
and $D=\Theta\left(\frac{T}{\sqrt{\ell}}\right).
$
Substituting
these choices and setting $\beta = 0.1$
gives the bound.
\end{proof}

The same approach extends to pure differential privacy. The only difference is that we modify the noise scale in
\Cref{alg:recomputation} to account for the linear
composition of pure differential privacy. Specifically,
with $K=\lceil T/\ell\rceil$ checkpoints, we add
independent Laplace noise of scale $KD/\eps$ at each
checkpoint. This gives an accuracy bound of
$\alpha=
O\left(
\frac{T^2}{D}
+D\ell
+\frac{DT}{\eps\ell}\log\frac{T}{\beta}
\right)$.
Choosing
$
\ell=\Theta\left(
\sqrt{\frac{T}{\eps}\log\frac{T}{\beta}}
\right)$ and $D=\Theta\left(\frac{T}{\sqrt{\ell}}\right),$
we obtain
$
\alpha=
O\left(
T^{5/4} \cdot
\left(\frac{\log T}{\eps} \right)^{1/4}
\right).
$

\subsection{Efficiently Computing Proxy Statistics}\label{sec:itemeff}
In this section, we give an efficient implementation of the algorithm achieving the running time stated in \Cref{thm:upper-item}.

Instantiating the recomputation algorithm with our proxy statistics requires computing the statistics at each checkpoint. For the statistic $F_D$ defined in \eqref{eq:lp}, this requires solving a potentially expensive LP at each checkpoint. The statistic $F'_D$ (defined in \Cref{eq:compeffproxy}) can be
computed more efficiently. Directly computing it at each checkpoint can be done by computing the degrees of every node,
enumerating triangles, and evaluating
their weights from the degrees of their vertices. Using
standard triangle enumeration algorithms \cite{ChibaN85}, this takes
$O(n+m^{3/2})$ time and $O(n+m)$ space per checkpoint, where $m$ is the number of edges in the graph at the checkpoint. Since $m \leq T$, the amortized computation time per time step is $\widetilde O(n/T^{1/3}+T^{7/6})$, suppressing the
dependence on $\eps$ and $\delta$.

\paragraph{Improved Dynamic Computation.} In fact, the statistic $F'_D$ can be computed even more efficiently (in expected time $\tilde{O}(T)$). We describe the procedure for an edge insertion $uv$ at
time $t$. Let $G=G_{t-1}$ denote the graph before the
insertion, so that $G_t=G\cup\{uv\}$. Throughout this
discussion, all degrees, neighborhoods, and triangle counts
refer to $G$, unless otherwise specified.

Let $h(d)=\min\{1,D/d\}$ for $d\ge 1$, with $h(0)=1$,
and let $a_u$ denote the number of triangles containing
$u$ in which $u$ has maximum degree.
Define $a_v$ analogously. Then, upon inserting $uv$,
the change in our statistic is
\begin{align}\label{eq:update}
F'_D(G \cup {uv})-F'_D(G)
={}&
\sum_{w\in N_G(u)\cap N_G(v)}
h\bigl(\max\{\deg_G(u)+1,\deg_G(v)+1,
                   \deg_G(w)\}\bigr)\\
&-a_u\bigl(h(\deg_G(u))-h(\deg_G(u)+1)\bigr) \nonumber\\
&-a_v\bigl(h(\deg_G(v))-h(\deg_G(v)+1)\bigr). \nonumber
\end{align}
The first term accounts for new triangles,
while the remaining {\em correction} terms account for the decrease in
the weights of existing triangles. Since $uv$ was not
previously an edge, no existing triangle contains both
$u$ and $v$, so these corrections do not double-count
any triangle.

We update the statistic at each time step by computing its change. To do this efficiently,
we maintain three auxiliary data structures:
(i) adjacency hash tables for each vertex,
(ii) the number of triangles $\mathcal T_u$ containing
each vertex $u$ and $\mathcal T_{uv}$ containing each
edge $uv$, and
(iii) a balanced search tree storing vertices ordered
by degree. These data structures
take $O(n+m)$ space.

All three data structures can be maintained efficiently under edge
updates. When an edge $uv$ is inserted, we enumerate
its common neighbors $N_G(u)\cap N_G(v)$ by scanning
the smaller neighborhood and checking membership in
the other. Each common neighbor $w$ corresponds to a
new triangle $uvw$, allowing us to update
the triangle counts associated with its three vertices
and two existing edges in constant time. We initialize
$\mathcal T_{uv}$ to $|N_G(u)\cap N_G(v)|$.

Using adjacency hash tables, these operations take
$O(1+\min\{\deg_G(u),\deg_G(v)\})$ expected time,
since adjacency queries take expected constant time
\cite{DietzfelbingerKMMRT94}. Updating the adjacency
tables takes expected constant time, while
updating the positions of $u$ and $v$ in the
degree-ordered search tree takes $O(\log n)$ time,
since only these two vertices change degree.

Next, we use the auxiliary structures
to compute the correction terms $a_u$ and $a_v$.
Let
$
S_u=\{w\in N_G(u):\deg_G(w)>\deg_G(u)\}
$
be the neighbors of $u$ with strictly larger degree.
By inclusion-exclusion,
$
a_u=\mathcal T_u-\sum_{w\in S_u}\mathcal T_{uw}
    +|E(G[S_u])|,
$
where $G[S_u]$ is the subgraph induced by $S_u$.

{We}
only need to compute $a_u$ when
$\deg_G(u)+1>D$, since otherwise
$h(\deg_G(u))=h(\deg_G(u)+1)$.
In this case, each vertex in $S_u$ has degree
greater than $D$, and there are at most $\frac {2m}D$ such vertices in the graph.

We can therefore enumerate all vertices with degree
greater than $\deg_G(u)$ using the degree-ordered
search tree in $O(\log n+m/D)$ time. We identify $S_u$ by checking adjacency
to $u$, and compute $\sum_{w\in S_u}\mathcal T_{uw}$
using the stored triangle counts. Finally, we compute
$|E(G[S_u])|$ by checking adjacency between every
pair of vertices in $S_u$. Since $|S_u|\le 2m/D$,
these operations take expected time
$
O\left(1+(m/D)^2+\log n\right).$
The same bound applies to computing $a_v$.

We compute the change in $F'_D$ using the
update formula above in constant additional time. Since the degrees are stored
explicitly, each evaluation of
$h(\cdot)=\min\{1,D/\cdot\}$ takes constant time. The
contribution of new triangles (the first term in \Cref{eq:update}) can be computed when common neighbors of $u$ and $v$ are enumerated, and the
corrections require only the values $a_u$ and $a_v$
and evaluations of $h(\cdot)$.

Combining the cost of computing the change in the
statistic with that of updating the auxiliary data
structures, we obtain an expected update
time of
\[
O\left(
1+\min\{\deg_G(u),\deg_G(v)\}
+(m/D)^2+\log n
\right),
\]
using $O(n+m)$ space. Edge deletions are handled
analogously by reversing the insertion calculation.
Once the statistic is maintained dynamically, each
checkpoint of the periodic recomputation algorithm
requires only constant additional time to sample
and add independent Laplace noise.

Finally, since the stream starts empty, $m\le T$
and $\deg_G(u)\le\min\{n,T\}$ for every vertex $u$.
For our choice $D=\widetilde\Theta(T^{5/6})$,
the expected update time (with the dependence on the privacy parameters suppressed) is therefore
\[
\widetilde O\left(
1+\min\{n,T\}+T^{1/3}+\log n
\right).
\]
In particular, when $n\ge T$ and $n$ is polynomially
bounded in $T$, the dynamic implementation achieves
$\widetilde O(T)$ expected computation time per time step,
compared to
$\widetilde O(n/T^{1/3}+T^{7/6})$ amortized time per time step for recomputing the statistic from scratch at each
checkpoint.

\subsection*{Acknowledgments}

AZ is supported by an NSERC Canada Graduate Research Scholarship (CGRS-D).

\subsection*{AI Disclosure}

The authors discovered the results in interactive sessions with ChatGPT {and then digested, structured and framed them.} AI tools were used to assist with editing and improving the exposition, and to provide feedback on mathematical arguments.
{The authors
{restructured and rewrote}
proof approaches and techniques to improve exposition and conceptual understanding.}
All results, proofs, and claims in the paper were verified by the authors, who take full responsibility for the contents of the paper as well as their exposition.

\AtNextBibliography{\small}
\printbibliography[heading=bibintoc]

\appendix

\section*{Appendix}
\addcontentsline{toc}{section}{Appendix}

\section{Additional Background on Differential Privacy}
\label{sec:dp-prelims}

\begin{definition}[Sensitivity] Let $k\in\mathbb{N}$ and $f:\cX \rightarrow \mathbb{R}^k$
be a function. Let $p\in\{1,2\}$.
The \emph{$\ell_p$-sensitivity of $f$}, denoted by $\Delta_p$, is defined as
    $\Delta_p=\max_{x\sim y}\|f(x)-f(y)\|_p.$
\end{definition}

\begin{lemma}[Laplace mechanism~\cite{DworkMNS16}] \label{lem:Laplacemech} Let $k\in\N$ and $\eps>0$ and $f:\cX^n \rightarrow \mathbb{R}^k$
be a function
with $\ell_1$-sensitivity $\Delta_1$.
The Laplace mechanism is defined as
$\cA(x)=f(x)+(Z_1,\dots,Z_k)$, where the $Z_i \sim
\Lap(\Delta_1/\eps)$ are independent for all $i\in[k]$. The Laplace mechanism is $(\eps,0)$-DP.
\end{lemma}

\begin{lemma}[Gaussian mechanism~\cite{BlumDMN05,BunS16}]\label{lem:gaussianmech}
 Let $k\in\mathbb{N}$ and $f:\cU^{*}\rightarrow \mathbb{R}^k$
be a function  with $\ell_2$-sensitivity $\Delta_2$.
Let $\eps\in(0,1)$, $\delta\in(0,1)$,
$c \geq \sqrt{2 \ln(1.25/\delta)}$,
and $\sigma\geq c\Delta_2/\eps$.
The Gaussian mechanism is defined as $\mathcal{A}(x)=f(x)+(Z_1,\dots,Z_k)$, where the $Z_i\sim \cN(0,\sigma^2)$ are independent for all $i\in[k]$, and
is $(\eps,\delta)$-DP.
\end{lemma}

Differential privacy is robust to postprocessing (i.e., the application of an arbitrary randomized algorithm to the output of a differentially private algorithm), and its parameters degrade gracefully under composition.

\begin{lemma}[DP is robust to postprocessing \cite{DworkMNS16}]
\label{lem:post-proc}
Let $\cM:\cU^*\to \cY$ be a randomized algorithm that is $(\eps,\del)$-DP. Let $f:\cY\to \cZ$ be a randomized function. Then $f\circ \cM:\cU^*\to \cZ$ is $(\eps,\del)$-DP.
\end{lemma}

\begin{lemma}[Basic composition~\cite{DworkL09,DworkRV10,DworkKMMN06}]
\label{lem:composition_theorem}
Let $\eps_1,\eps_2> 0$ and $\delta_1,\delta_2\in[0,1)$.
Let $\cA_1 \colon \cU^* \to \cY$ be an $(\eps_1, \delta_1)$-DP algorithm and let $\cA_2 \colon \cU^* \times \cY \to \cZ$ be an $(\eps_2, \delta_2)$-DP algorithm.
Then for all $x\in\cU^*$, algorithm
$\cA_2(x,\cA_1(x))$
is $(\eps_1+\eps_2,\delta_1+\delta_2)$-DP.
\end{lemma}

\begin{lemma}[Advanced composition~\cite{DworkRV10}]
\label{lem:advanced_composition}
Let $k \geq 1$, $\eps \in (0,1]$, $\delta \in [0,1)$, and
$\delta' \in (0,1)$.
For each $i \in [k]$, let
$
\cA_i \colon \cU^* \times \prod_{j=1}^{i-1}\cY_j \to \cY_i
$
be an algorithm such that, for every fixed sequence of previous
outputs $(y_1,\ldots,y_{i-1})$, the map
$x \mapsto \cA_i(x,y_1,\ldots,y_{i-1})$ is $(\eps,\delta)$-DP.
Then the algorithm that, on input $x \in \cU^*$, sequentially computes $y_i = \cA_i(x,y_1,\ldots,y_{i-1})$
and outputs $(y_1,\ldots,y_k)$ is
$(\eps',k\delta+\delta')$-DP, where
$
\eps'
=
\eps\sqrt{2k\ln(1/\delta')}
+
2k\eps^2.
$
\end{lemma}

\section{Useful Probability Results}
\label{sec:prob-results}
This section contains standard useful tail bounds.

\begin{lemma}[Gaussian tail bound]
\label{lem:gauss-concen}
Let $a > 0$ and $Z \sim \cN(0, \sigma^2)$. Then $\Pr[ Z\geq a ] \leq \exp\left( \frac{-a^2}{2\sigma^2} \right)$.
\end{lemma}

\begin{proof}[Proof of \cref{lem:gauss-concen}]
    Let $Z\sim \cN(0,\sigma^2)$. A Gaussian random variable $Z\sim \cN(0,\sigma^2)$ has moment-generating function $M_Z(t) = \exp\left( \frac{\sigma^2 t^2}{2} \right)$. By the Chernoff bound,
    \[
        \Pr[Z\geq a] \leq \inf_{t > 0} \exp\paren{ \frac{\sigma^2 t^2}{2} - ta }.
    \]
    This expression is minimized at $t = \frac a{\sigma^2}$. Therefore,
    $
        \Pr[ Z\geq a ] \leq \exp\paren{ \frac{-a^2}{2\sigma^2} }.
    $
\end{proof}

\begin{lemma}[Maximum magnitude of Gaussians]
\label{lem:max-gauss}
    Let $\beta \in (0, 1)$
    and $m\in \N$.
    If $Z_i\sim \cN\paren{0, \sigma^2}$
    for all $i\in [m]$, then $\Pr\left[\max_{i\in[m]} |Z_i| \geq \sigma \sqrt{2\ln (2m/\beta)} \right] \leq \beta$.
\end{lemma}

\begin{proof}[Proof of \cref{lem:max-gauss}]
    For each $i\in[m]$, since the normal distribution is symmetric, \Cref{lem:gauss-concen} implies
    \[
        \Pr[ |Z_i| \geq a ] \leq 2 \exp\left( \frac{-a^2}{2\sigma^2} \right).
    \]
    Setting $a = \sigma \sqrt{2 \ln (2 m/\beta)}$ and taking a union bound over all $i \in [m]$ gives
    \[
        \Pr\left[ \max_{i\in[m]} |Z_i| \geq \sigma \sqrt{2 \ln (2m/\beta)} \right] \leq m \cdot \frac{\beta}{m} = \beta.
        \qedhere
    \]
\end{proof}

\begin{lemma}[Concentration of Gaussian polynomials]
\label{lem:gauss-hypercontractivity}
Let $k, m \in \N$, and let $X = (X_1, \ldots, X_m)$ consist of independent Gaussian random variables with mean zero, and let $p \colon \R^m \to \R$ be a polynomial of degree at most $k$ such that $\E[p(X)] = 0$. Then, for every $\beta \in (0, \frac{1}{e}]$, we have
$$
\Pr \left[|p(X)| > \big (2e \ln(1/\beta) \big)^{k/2} \sqrt{\Var(p(X))}\right] \leq \beta.
$$
\end{lemma}
\begin{proof}
For each $i \in [m]$, let $\sigma_i^2 = \Var(X_i)$ and write $X_i = \sigma_i Y_i$, where $Y_1, \ldots, Y_m$ are independent standard Gaussians. Then $q(Y) = p(\sigma_1 Y_1, \ldots, \sigma_m Y_m)$ is a polynomial of degree at most $k$ in $(Y_1, \ldots, Y_m)$, and since $\E[p(X)] = 0$, we have $\|q\|_2 = \sqrt{\E[q(Y)^2]} = \sqrt{\Var(p(X))}$. Note that if $\Var(p(X))) = 0$ then the claim is trivial. Otherwise, by hypercontractivity of the Gaussian distribution (see \cite[Theorem 22]{ODonnellSTK21} and \cite[Theorems 9.22 and 9.23]{ODonnell14}), for every $u \geq (2e)^{k/2}$, we have
$$
\Pr[|q(Y)| \geq u \|q\|_2] \leq \exp \left(-\frac{k}{2e} u^{2/k}\right).
$$
Setting $u =(2e \ln(1/\beta))^{k/2} \geq (2e)^{k/2}$ implies the statement.
\end{proof}

\section{Useful Matrix Identities}
\label{sec:matrix-identities}

This section contains identities and moment bounds for $\tri(\cdot)$ and the inner product $\inn{\cdot, \cdot}$.

\begin{lemma}
\label{lem:tri}
    \label{item:tri-expansion} For all symmetric matrices $A, B \in \R^{n \times n}$ with zero diagonal,
    $$
    \tri(A + B) = \tri(A) + \inn{A^2, B} + \inn{A, B^2} + \tri(B).
    $$
\end{lemma}

\begin{proof}
By the definition of $\tri$,
\begin{align*}
\tri(A+B) &= \sum_{i<j<k} (A_{ij} + B_{ij})(A_{ik} + B_{ik})(A_{jk} + B_{jk}) \\
&= \tri(A) + \tri(B) + \sum_{i<j<k} \big(B_{ij} A_{ik} A_{jk} + A_{ij} B_{ik} A_{jk} + A_{ij} A_{ik} B_{jk}\big) \\
&\qquad + \sum_{i<j<k} \big(A_{ij} B_{ik} B_{jk} + B_{ij} A_{ik} B_{jk} + B_{ij} B_{ik} A_{jk}\big) \\
&= \tri(A) + \tri(B) + \sum_{i<j} B_{ij} \sum_{k \neq i,j} A_{ik} A_{kj} + \sum_{i<j} A_{ij} \sum_{k \neq i,j} B_{ik} B_{kj} \\
&= \tri(A) + \tri(B) + \sum_{i<j} B_{ij} (A^2)_{ij} + \sum_{i<j} A_{ij} (B^2)_{ij} \tag*{using zero diagonals} \\
&= \tri(A) + \inn{A^2, B} + \inn{A, B^2} + \tri(B). \tag*{using definition of $\inn{\cdot,\cdot}$}
\end{align*}
\end{proof}

\section{Deferred Proofs for Event-Level Algorithms}
\label{sec:deferred-event-level}

This section contains several deferred proofs from \Cref{sec:event-level-algorithms}.

\subsection{Checkpoint-and-Interpolate Framework}
\label{sec:deferred-check-interp}

We first prove \Cref{lem:noisy-adj}, which is used in several of our event-level algorithms, and then prove the privacy of \Cref{alg:simple} (\Cref{lem:privacy-checkpoint-interp}).

\begin{proof}[Proof of \Cref{lem:noisy-adj}]
Consider the algorithm $\mechadj$ obtained by running the tree mechanism $\treemech$ of \cref{lem:tree-mech} with parameters $(\eps, \del, T, \Delta = 2)$ on the stream $\mathbf X = (X_1, \ldots, X_T)$, where $X_t = A_t - A_{t-1}$, and outputting $\mechadj(\mathbf G[1:t]) := \clip_\tau(\treemech(0, t))$ for each $t \in [T]$, where, for $\tau > 0$, $\clip_\tau(\cdot)$ clips every entry of a matrix to $[-\tau, \tau]$. We analyze the privacy and accuracy of this algorithm.
Note that each $X_t$ is a symmetric matrix with zero diagonal, and $\sum_{s = 1}^t X_s = A_t$, since $A_0 = 0$.

\textit{(Privacy.)}
Fix event-level neighboring
dynamic graph sequences $\mathbf G$ and $\mathbf G'$
differing on edge $\{u, v\}$, with adjacency matrices $A_t, A_t'$ and $X_t, X'_t$ as defined above.
By the privacy of the tree mechanism (\cref{lem:tree-mech}), it suffices to show $\sum_{t \in [T]} \|X_t - X_t'\| \leq 2$ (where the norm $\|\cdot\|$ is as in \cref{sec:prelims}).
Let $e_{uv}$ be the symmetric matrix with ones in positions $(u, v)$ and $(v, u)$, and zeroes elsewhere. Then there exist $t_1 \leq t_2$ (possibly $t_2 = T$) such that, for all $t \in \{t_1, \ldots, t_2\}$, the matrices $\Lambda_t := A_t - A_t'$ are either all $e_{uv}$ or all $-e_{uv}$, and all matrices $\Lambda_t$ for $t$ outside of this range are $0$. W.l.o.g., suppose that $\Lambda_t=e_{uv}$ for all $t$ in the range. Since $X_t - X_t' = \Lambda_t - \Lambda_{t-1}$, this is nonzero only for $t \in \{t_1, t_2 + 1\}$, where it equals $\pm e_{uv}$.
Therefore,  $\sum_{t \in [T]} \|X_t - X_t'\| \leq 2$. Clipping is post-processing (\Cref{lem:post-proc}), so $\mechadj$ is event-level $(\eps, \del)$-edge-DP.

\textit{(Accuracy.)}
For each $t \in [T]$, let $Z_t := \treemech(0, t) - A_t = \treemech(0, t) - \sum_{s=1}^t X_s$, so that $\mechadj(\mathbf G[1:t]) = \clip_\tau(A_t + Z_t)$. Part \ref{item:adj-bounded} holds since $Z_t$ and $A_t$ are symmetric with zero diagonal, and clipping preserves this and puts every entry in $[-\tau, \tau]$. By \Cref{lem:tree-mech} (with $\Delta = 2$), each $Z_t$ is a symmetric matrix with zero diagonal, with entries $(Z_t)_{ij} \sim \cN(0, \sigma^2)$ with $\sigma \le 6\,\cedp \log T$ for $i < j$. Since $Z_t$ is symmetric with zero diagonal, $\|Z_t\|_{\max} = \max_{i < j} |(Z_t)_{ij}|$.
By \Cref{lem:max-gauss},
$$
\Pr \left[\max_{t \in [T]} \|Z_t\|_{\max} \geq \sigma \sqrt{2 \ln \left(200\, T \tbinom{n}{2} \right)} \right] \leq \frac{1}{100},
$$
where we use that $\max_{t \in [T]} \|Z_t\|_{\max}$ is a maximum of $T \tbinom{n}{2}$ variables.
Since $1 + \sigma\sqrt{2\ln(200\,T\tbinom{n}{2})} \leq 1 + 6\cedp\log T\sqrt{2\ln(200Tn^2)} = \tau$, with probability at least $0.99$
every entry of $A_t + Z_t$ has magnitude less than $\tau$, so nothing is clipped and $\mechadj(\mathbf G[1:t]) = A_t + Z_t$ for all $t$. This proves part \ref{item:adj-gaussian}.
\end{proof}

\begin{proof}[Proof of \cref{lem:privacy-checkpoint-interp}]
We view \Cref{alg:simple} as the adaptive composition of four algorithms, which respectively produce: snapshots $\tA_s$, checkpoints $Y_s$, the outputs of $\cW$, and the counts $\treemech_Q$. Note that the algorithm producing $\treemech_Q$ takes as input the releases of other algorithms (through the snapshots $\tA_s$ and wedge estimates $W_s$). Thus, by post-processing and adaptive composition (\Cref{lem:post-proc,lem:composition_theorem}), it suffices to show that the releases of the snapshots $\tA_s$ and checkpoints $Y_s$ are each $(\frac{\eps}{5}, \frac{\del}{5})$-DP,
that the wedge estimates $(W_s)_s$ are $(\frac{2\eps}{5}, \frac{2\del}{5})$-DP for every fixed value of the snapshots $\tA_s$,
and that $\treemech_Q$ is $(\frac{\eps}{5}, \frac{\del}{5})$-DP for every fixed value of $\tA_s$ and $W_s$.

\emph{(Snapshots.)} By \cref{lem:noisy-adj}, the algorithm releasing all the snapshots $\tA_s$ is $(\eps/5,\del/5)$-DP.

\emph{(Checkpoints.)} By the privacy of the Gaussian mechanism (\cref{lem:gaussianmech}) it suffices to show that the vector $(\tri(A_s))_s$ has $\ell_2$-sensitivity at most $n\sqrt{T/\ell}$. This holds because the vector has $T/\ell$ coordinates, and changing one edge changes each of them (i.e., the triangle count) by at most $n$.

\emph{(Wedge estimates.)} This holds by \Cref{def:wedge-estimator}\ref{item:wedge-private}, since $\cW$ is a wedge estimator with privacy parameters $(\frac{2\eps}{5}, \frac{2\del}{5})$.

\emph{($\treemech_Q$.)} Fix event-level edge neighbors $\mathbf G, \mathbf G'$ that differ on edge $\{u, v\}$ during $[t_1, t_2]$.\footnote{This step and \Cref{lem:noisy-adj} are where we use event-level privacy: item-level neighbors may differ in every update to $\{u,v\}$, so their increment streams could differ at all $T$ time steps.} Fix the snapshots $(\tA_s)_s$ and the wedge estimates $(W_s)_s$, so that the increment stream $\mathbf g = (g_1, \ldots, g_T)$ fed to $\treemech_Q$ with $g_t = Q_t - Q_{t-1}$ is a fixed function of the input stream.

By the privacy of the tree mechanism (\Cref{lem:tree-mech}), it suffices to show that the increment streams $\mathbf g$ and $\mathbf g'$ that respectively result from $\mathbf G$ and $\mathbf G'$ satisfy $\|\mathbf{g - g'}\|_1 \leq \Delta = 2 \mu_W + 6 n \tau + 4 \ell \tau$.
Each increment $g_t = Q_t - Q_{t-1}$ is the change in $Q_t = \inn{W_s, D_t} + \inn{\tA_s, D_t^2} + \tri(D_t)$ caused by an edge arrival/removal/no-op at time $t$, which changes $D_t$ by $\pm e_{ij}$ for some pair $\{i,j\}$. This changes $\inn{W_s, D_t}$ by $\pm (W_s)_{ij}$, changes $\inn{\tA_s, D_t^2}$ by $\pm \sum_{k \neq i,j} ((\tA_s)_{ik} (D_t)_{kj} + (D_t)_{ik} (\tA_s)_{kj})$, and changes $\tri(D_t)$ by $\pm (D_t^2)_{ij}$. Since the entries of $W_s$, $\tA_s$ and $D_t$ have magnitude at most $\wedgeoutputbd_W$, $\tau$ and $1$ respectively, so every increment to $Q_t$ has magnitude at most $\mu_W + 2n \tau + n \leq \mu_W + 3n \tau$. At $t \in \{t_1, t_2 + 1\}$, exactly one of the two streams has a no-op, giving $|g_t - g_t'| \leq \mu_W + 3n \tau$.
At all other times, the two streams make the same update, so the change in $\inn{W_s, D_t}$ is the same for both. Moreover, the matrices $D_{t-1}$ and $D'_{t-1}$ differ in at most the entry $\{u, v\}$, and only within the blocks containing $t_1$ and $t_2+1$, which contribute at most $\ell$ timesteps each. At each of these times $t \notin \{t_1, t_2+1\}$, the entry $\{u, v\}$ changes at most one term of each of the two sums above, so $|g_t - g_t'| \leq \tau +1 \leq 2 \tau$.  At all remaining times, we have $g_t = g_t'$. Thus,
\[
\|\mathbf{g - g'}\|_1 \leq 2(\mu_W + 3n \tau) + 2 \ell \cdot 2 \tau = 2 \wedgeoutputbd_W + 6n \tau + 4 \ell \tau = \Delta.
\qedhere
\]
\end{proof}

\subsection{Simple Wedge Estimator}
\label{sec:deferred-simple-wedge}

We now prove \cref{lem:simple-wedge}.

\begin{proof}[Proof of \cref{lem:simple-wedge}]
The estimator $W_s = \tA_s^2$ is a post-processing of the private matrix $\tA_s$, so it uses no privacy budget and satisfies \Cref{def:wedge-estimator}\ref{item:wedge-private} for any privacy parameters (namely $(0,0)$). For the output bound, note that the entries of $\tA_s$ are in $[-\tau, \tau]$, so each entry of $\tA_s^2$ is a sum of at most $n$ products of magnitude at most $\tau^2$, giving $\wedgeoutputbd_W = n \tau^2$ and thereby satisfying \Cref{def:wedge-estimator}\ref{item:wedge-bounded}.

We now establish the error bound. By \Cref{lem:noisy-adj}\ref{item:adj-gaussian}, with probability at least $0.99$ we have that $\tA_s = A_s + Z_s$ for all $s$, where the entries of $Z_s$ are independent with variance at most $\bar \sigma^2$.
We bound the error conditioned on this event.

Fix a time $t$ in the block that starts at time $s$. Since $\tA_s^2 - A_s^2 = A_s Z_s + Z_s A_s + Z_s^2$, the error for triangles with one new side is
\begin{align*}
    \inn{W_s, D_t} - \inn{A_s^2, D_t} = \inn{\tA_s^2 - A_s^2, D_t} = \underbrace{\inn{A_s Z_s + Z_s A_s, D_t}}_{E_{AZ}} + \underbrace{\inn{Z_s^2, D_t}}_{E_{ZZ}}.
\end{align*}
Intuitively, $E_{AZ}$ is the main source of error, as it is scaled according to the whole graph $A_s$ at time $s$, whereas $E_{ZZ}$ only involves the noise and the at most $\ell$ updates in $D_t$. To understand each term, we write them out as sums:
\begin{equation}
\label{eqn:alg1-error-terms}
\begin{aligned}
    E_{AZ} &= \inn{A_s Z_s + Z_s A_s, D_t} = \sum_{i < j \in [n]} (D_t)_{ij} \sum_{k \neq i,j} \left((A_s)_{ik} (Z_s)_{kj} + (Z_s)_{ik} (A_s)_{kj}\right), \\
    E_{ZZ} &= \inn{Z_s^2, D_t} = \sum_{i < j \in [n]} (D_t)_{ij} \sum_{k \neq i,j} (Z_s)_{ik} (Z_s)_{kj}.
\end{aligned}
\end{equation}
So $E_{AZ}$ sums over triangles with one $D_t$-side, one $Z_s$-side, and one $A_s$-side, and $E_{ZZ}$ sums over triangles with one $D_t$-side and two $Z_s$-sides.

For $i \in [n]$, let $\deg_{A_s}(i)$ and $\deg_{D_t}(i)$ be the degree of node $i$ in the graphs given by $A_s$ and $D_t$ respectively. Since the graphs given by $A_s$ and $D_t$ have at most $\min \{\frac{n^2}{2}, T\}$ and $\ell$ edges, respectively,
\begin{equation}
\label{eqn:alg1-sum-of-degs}
\sum_{i \in [n]} \deg_{A_s}(i) \leq \min \{n^2, 2T\}
\qquad \text{and} \qquad
\sum_{i \in [n]} \deg_{D_t}(i) \leq 2 \ell.
\end{equation}

Since the entries of $Z_s$ are independent with mean zero, every summand in \Cref{eqn:alg1-error-terms} has mean zero, giving $\E[\inn{W_s, D_t} - \inn{A_s^2, D_t}] = 0$. We now bound the variance of each term.

\textit{(Bounding the variance of $E_{AZ}$.)}
Note that $E_{AZ}$ is just a count of triangles consisting of a $D_t$-side, a $Z_s$-side and an $A_s$-side, so we can equivalently count the $Z_s$-sides first to get
\[
    E_{AZ}
    = \sum_{i < j \in [n]} (Z_s)_{ij} \sum_{k \neq i,j} \left((D_t)_{ik}(A_s)_{kj} + (A_s)_{ik} (D_t)_{kj}\right).
\]
From this, since $\Var((Z_s)_{ij}) \leq \bar\sigma^2$ and $(Z_s)_{ij}$ are independent, we have
$\Var(E_{AZ}) \leq \sum_{i < j} (a_{ij} + a_{ji})^2 \bar \sigma^2,$
where $a_{ij}$ is the number of nodes $k$ such that $\{i,k\}$ and $\{j,k\}$ are edges in $A_s$ and $D_t$ respectively (so that $a_{ij} + a_{ji}$ counts both cases). Clearly $a_{ij} \leq \min \{\deg_{A_s}(i), \deg_{D_t}(j)\}$, giving $a_{ij}^2 \leq \deg_{A_s}(i)\deg_{D_t}(j)$. Therefore, using \Cref{eqn:alg1-sum-of-degs},
\begin{align*}
    \Var(E_{AZ}) &\leq \sum_{i < j} (a_{ij} + a_{ji})^2 \bar \sigma^2 \leq 2\bar\sigma^2 \sum_{i \neq j} a_{ij}^2 \leq 2\bar\sigma^2 \Big(\sum_{i} \deg_{A_s}(i)\Big)\Big(\sum_{j} \deg_{D_t}(j)\Big) \\
    &\leq 4\bar\sigma^2 \ell \min\{n^2, 2T\},
\end{align*}
where in the second inequality we use $(a+b)^2 \leq 2a^2 + 2b^2$.

\textit{(Bounding variance of $E_{ZZ}$.)}
The products $(Z_s)_{ik} (Z_s)_{kj}$ in \Cref{eqn:alg1-error-terms} are uncorrelated, since any two distinct products differ in an entry of $Z_s$ that has mean zero. So, we directly bound
\[
    \Var(E_{ZZ})
    = \Var \Big( \sum_{i < j \in [n]} (D_t)_{ij} \sum_{k \neq i,j} (Z_s)_{ik} (Z_s)_{kj}\Big)
    \leq \sum_{i < j} (D_t)^2_{ij} \sum_{k \neq i,j} \Var((Z_s)_{ik} (Z_s)_{kj})
    \leq  \ell \cdot n \cdot \bar\sigma^4,
\]
where we use that $D_t$ has at most $\ell$ nonzero entries above the diagonal each in $\{\pm 1\}$ and that $\Var((Z_s)_{ik} (Z_s)_{kj}) \leq \bar \sigma^4$.

Since the standard deviation of a sum is at most the sum of the standard deviations, we have
\[
    \sqrt{\Var(\inn{W_s, D_t} - \inn{A_s^2, D_t})} \leq \sqrt{\Var(E_{AZ})} + \sqrt{\Var(E_{ZZ})}
    \leq 2 \bar\sigma \sqrt{\ell \cdot \min \{n^2, 2T\}} + \bar\sigma^2 \sqrt{n \ell}.
\]
Note that $\inn{W_s, D_t} - \inn{A_s^2, D_t}$ is a polynomial of degree $2$ in the mean-zero Gaussian entries $(Z_s)_{ij}$ with $i < j$. So, applying \Cref{lem:gauss-hypercontractivity} with $\beta = \frac{1}{100 T}$, for each $t$, with probability at least $1 - \frac{1}{100T}$, we have
$$
|\inn{W_s, D_t} - \inn{A_s^2, D_t}| \leq 2e \ln(100T) \sqrt{\Var(\inn{W_s, D_t} - \inn{A_s^2, D_t})} \leq \wedgeerr_W,
$$
where we set $\wedgeerr_W := 2e\ln(100T) \cdot (2 \bar\sigma \sqrt{\ell \cdot \min \{n^2, 2T\}} + \bar\sigma^2 \sqrt{n \ell})$.
By a union bound over times $t$ and the event that $\tA_s = A_s + Z_s$, with probability at least $1 - \frac{1}{100} - \frac{1}{100} \geq \frac{24}{25}$, we have $|\inn{W_s, D_t} - \inn{A_s^2, D_t}| \leq \wedgeerr_W$ for every block start $s$ and every time $t$ in the block starting at $s$, proving \Cref{def:wedge-estimator}\ref{item:wedge-accurate}.
\end{proof}

\subsection{Improved Wedge Estimator}
\label{sec:deferred-better-wedge}

We now prove \cref{lem:better-wedge-estim}. The proof uses \cref{clm:lin}, whose proof we present immediately following this one.

\begin{proof}[Proof of \cref{lem:better-wedge-estim}]
We now prove privacy and accuracy of \cref{alg:better-wedge-estim}.
Both guarantees rely on the properties of $\widehat L_s$ (on Line~\ref{line:lhat}) stated in the following claim.

\begin{claim}
\label{clm:lin}
Fix the reference snapshots $(\coarseA_{s_0})_{s_0}$, and suppose their entries are in $[-\tau, \tau]$. Then
\begin{enumerate}[label=(\alph*)]
    \item \label{item:lin-private} the sequence $(\Lh_s)_s$ is event-level $(\frac{\eps_W}{2}, \frac{\del_W}{2})$-edge-DP; and
    \item \label{item:lin-gaussian} there are random matrices $R_s \sim \cN(0, \sigma^2 I)$ for some $\sigma \leq \sigma_L$ such that, with probability at least $0.99$, we have $\Lh_s = (\coarseA_{s_0}A_s + A_s\coarseA_{s_0}) + R_s$ for all block starts $s$.
\end{enumerate}
\end{claim}

We prove the claim {after this proof.}
It roughly follows from the privacy and accuracy of the Gaussian and tree mechanisms, since changing an edge $\set{u,v}$ changes $\coarseA_{s_0}A + A\coarseA_{s_0}$ by a matrix with at most $2n$ nonzero entries of magnitude at most $\tau$, and event-level neighbors differ in at most two increments of the form $L_t$.

\textit{(Privacy.)} Fix the snapshots $(\tA_s)_s$. Each $W_s$ is a post-processing of the reference snapshots $\coarseA_{s_0}$ and the estimates $\Lh_s$. By \Cref{lem:noisy-adj}, the reference snapshots are event-level $(\frac{\eps_W}{2}, \frac{\del_W}{2})$-edge-DP and have entries in $[-\tau, \tau]$. By \Cref{clm:lin}\ref{item:lin-private}, $(\Lh_s)_s$ is event-level $(\frac{\eps_W}{2}, \frac{\del_W}{2})$-edge-DP for every fixed value of the reference snapshots. Thus, by adaptive composition and post-processing (\Cref{lem:composition_theorem,lem:post-proc}), $(W_s)_s$ is event-level $(\eps_W, \del_W)$-edge-DP.

\textit{(Output bound.)} Since the entries of $\tA_s$ and $\coarseA_{s_0}$ are in $[-\tau, \tau]$, the entries of $\tA_s^2$, $\coarseA_{s_0} \tA_s$, and $\tA_s \coarseA_{s_0}$ have magnitude at most $n \tau^2$. Furthermore, since {$\Lh_s$ is clipped to $[-\tau_L, \tau_L]$}, every entry of $W_s = \tA_s^2 - ((\coarseA_{s_0}\tA_s + \tA_s\coarseA_{s_0}) - \Lh_s)$ has magnitude at most $3 n \tau^2 + \tau_L =: \wedgeoutputbd_W$.

\textit{(Error bound.)} By \Cref{lem:noisy-adj} applied to $\mechadj^A$ and $\mechadj^\coarseA$, along with \Cref{clm:lin}\ref{item:lin-gaussian} (which applies since the reference snapshots always have entries in $[-\tau,\tau]$),
with probability at least $0.97$ for all $s$ we have
\begin{equation}
\label{eqn:snapshots-noise-matrices}
    \tA_s = A_s + Z_s, \qquad \coarseA_{s_0} = A_{s_0} + V_{s_0}, \qquad \Lh_s = (\coarseA_{s_0} A_s + A_s \coarseA_{s_0}) + R_s,
\end{equation}
where $Z_s$, $V_{s_0}$, and $R_s$ are independent Gaussian matrices with entries of mean zero and variance at most $\bar\sigma^2$, $\bar\sigma^2$, and $\sigma_L^2$, respectively.
We condition on this event.

Fix a time $t$ in the block that starts at time $s$, which lies in the epoch that starts at time $s_0$. Let $B_s := A_s - A_{s_0}$ be the matrix of updates in the current epoch up to time $s$. Then
\begin{align*}
    W_s - A_s^2
    &= (\tA_s^2 - A_s^2) - ((\coarseA_{s_0} \tA_s + \tA_s \coarseA_{s_0}) - \Lh_s) \\
    &= (A_s Z_s + Z_s A_s + Z_s^2) - (\coarseA_{s_0} Z_s + Z_s \coarseA_{s_0} - R_s) \tag*{using $\tA_s = A_s + Z_s$ and the definition of $\Lh_s$} \\
    &= (B_s Z_s + Z_s B_s) - (V_{s_0} Z_s + Z_s V_{s_0}) + R_s + Z_s^2. \tag*{using $\coarseA_{s_0} = A_{s_0} + V_{s_0}$ and $B_s = A_s - A_{s_0}$}
\end{align*}
Comparing to the simple wedge estimator $\wedgesimple$ for which $\tA_s^2 - A_s^2 = (A_s Z_s + Z_s A_s) + Z_s^2$, the whole graph $A_s$ is replaced by the recent updates $B_s$, at the cost of the noise $V_{s_0}$ in $\coarseA_{s_0}$ and the noise $R_s$ in $\Lh_s$. Therefore,
\begin{equation}
\label{eqn:alg2-new-terms}
\inn{W_s - A_s^2, D_t} = \underbrace{\inn{B_s Z_s + Z_s B_s, D_t}}_{E_{BZ}} \, - \, \underbrace{\inn{V_{s_0} Z_s + Z_s V_{s_0}, D_t}}_{E_{VZ}} \, + \, \underbrace{\inn{R_s, D_t}}_{E_R} \, + \, \underbrace{\inn{Z_s^2, D_t}}_{E_{ZZ}},
\end{equation}
where $E_{ZZ}$ is the same as in \Cref{eqn:alg1-error-terms}, $E_{BZ}$ is the noise from the epoch updates, $E_{VZ}$ is the noise from $\coarseA_{s_0}$, and $E_R$ is the noise from $\Lh_s$.
Since $Z_s, V_{s_0}$ and $R_s$ are independent with mean zero, every summand of every term has mean zero, giving $\E[\inn{W_s - A_s^2, D_t}] = 0$.

We now bound the variances of the terms. By the proof of \Cref{lem:simple-wedge}, we have $\Var(E_{ZZ}) \leq n \bar\sigma^4 \ell$. For the other terms we have the following bounds:

\textit{(Bounding variance of $E_{BZ}$.)}
    Similar to $E_{AZ}$ in \eqref{eqn:alg1-error-terms}, the term $E_{BZ}$ sums over triangles with one $D_t$-side, one $B_s$-side, and one $Z_s$-side. Since the graph corresponding to $B_s$ has at most $\min \{\frac{n^2}{2}, \ell_0\}$ edges, its degrees sum to at most $\min\{n^2, 2 \ell_0\}$. Furthermore, $D_t$ has at most $\ell$ nonzero entries, so its degrees sum to at most $2 \ell$. So, by a similar argument as in the proof of \Cref{lem:simple-wedge} with $A_s$ replaced by $B_s$, we have
    $$
    \Var(E_{BZ}) \leq 2 \bar \sigma^2 \Big(\sum_{i} \deg_{B_s}(i)\Big) \Big(\sum_j \deg_{D_t}(j)\Big) \leq 4 \bar\sigma^2 \ell \cdot \min \{n^2, 2 \ell_0\},
    $$
    where $\deg_{B_s}(i)$ and $\deg_{D_t}(j)$ denote the degrees of nodes $i,j$ in the graphs corresponding to $B_s$ and $D_t$, respectively.

    \textit{(Bounding variance of $E_{VZ}.)$} Writing this term out as a sum, we have
    \[
        E_{VZ} = \sum_{i < j \in [n]} (D_t)_{ij} \sum_{k \neq i,j} \big((V_{s_0})_{ik} (Z_s)_{kj} + (Z_s)_{ik} (V_{s_0})_{kj}\big).
    \]
    The products $(V_{s_0})_{ik} (Z_s)_{kj}$ and $(Z_s)_{ik} (V_{s_0})_{kj}$ have variance at most $\bar\sigma^4$ and are uncorrelated, since any two distinct products differ in an entry that appears in only one of them and has mean zero. Therefore,
    \[
        \Var(E_{VZ}) = \sum_{i<j \in [n]} (D_t)_{ij}^2 \sum_{k \neq i,j} \left(\Var((V_{s_0})_{ik} (Z_s)_{kj}) + \Var((Z_s)_{ik} (V_{s_0})_{kj})\right) \leq 2n\bar\sigma^4 \ell.
    \]

    \textit{(Bounding variance of $E_R$.)} We have $E_R = \sum_{i < j \in [n]} (D_t)_{ij} (R_s)_{ij}$. Since the entries of $R_s$ are independent and have variance at most $\sigma_L^2$, we have
    \[
        \Var(\inn{R_s, D_t}) = \sum_{i < j \in [n]} (D_t)^2_{ij} \Var((R_s)_{ij}) \leq \ell \cdot \sigma_L^2.
    \]

Combining, since a standard deviation is at most the sum of standard deviations, the variance bounds above give
\begin{align*}
    \sqrt{\Var(\inn{W_s - A_s^2, D_t})} &\leq \sqrt{4 \bar\sigma^2 \ell \min \{2 \ell_0, n^2\}} + \sqrt{2n \bar\sigma^4 \ell} + \sqrt{\ell \sigma_L^2} + \sqrt{n \bar \sigma^4 \ell} \\
    &= 2 \bar\sigma \sqrt{\ell \cdot \min \{2 \ell_0, n^2\}} + (1 + \sqrt{2}) \bar\sigma^2 \sqrt{n \ell} + \sigma_L \sqrt{\ell}.
\end{align*}
The error $\inn{W_s - A_s^2, D_t}$ is a mean-zero polynomial of degree $2$ in the Gaussian entries of $Z_s$, $V_{s_0}$, and $R_s$. So, by \Cref{lem:gauss-hypercontractivity}, with probability at least $1 - \frac{1}{100T}$ we have
$$
|\inn{W_s - A_s^2, D_t}| \leq 2e \ln(100T) \sqrt{\Var(\inn{W_s - A_s^2, D_t})} \leq \wedgeerr_W,
$$
where we set $\wedgeerr_W = 2e\ln(100T) \cdot (2 \bar\sigma \sqrt{\ell \cdot \min \{2 \ell_0, n^2\}} + (1 + \sqrt{2}) \bar\sigma^2 \sqrt{n \ell} + \sigma_L \sqrt{\ell})$. By a union boud over the times $t \in [T]$ and the event that \Cref{eqn:snapshots-noise-matrices} holds, with probability at least $1 - \frac{1}{100} - \frac{3}{100} = \frac{24}{25}$, we have $|\inn{W_s - A_s^2, D_t}| \leq \wedgeerr_W$ for every block start $s$ and every time $t$ in the block starting at $s$. This gives \Cref{def:wedge-estimator}\ref{item:wedge-accurate}, completing the proof.
\end{proof}

We now prove \Cref{clm:lin}, using the notation of \Cref{alg:better-wedge-estim}.

\begin{proof}[Proof of \cref{clm:lin}]
Fix $(\coarseA_{s_0})_{s_0}$ (whose entries are in $[-\tau, \tau]$).

\emph{{Part (a).}} We view
{the computation of $(\Lh_s)_s$} as the composition of two algorithms, which release the {initial} estimates $\Lh^0$ and the outputs of $\treemech_L$. Since clipping is post-processing, by \Cref{lem:composition_theorem,lem:post-proc} it suffices to show that both releases are
{$(\frac{\eps_W}{4}, \frac{\del_W}{4})$}-DP.

Fix event-level neighboring streams $\mathbf G$ and $\mathbf G'$ that differ on edge $\{u, v\}$ during $[t_1, t_2]$, and let $A_t', X_t', L_t'$ denote the quantities $A_t, X_t, L_t$ for $\mathbf G'$. Changing the edge $\{u, v\}$ changes $\coarseA_{s_0} A + A \coarseA_{s_0}$ by $\pm E$, where $E = \coarseA_{s_0} e_{uv} + e_{uv} \coarseA_{s_0}$, which has at most $2n$ entries above the diagonal (corresponding to the entries of $\coarseA_{s_0}$ in rows $u$ and $v$). Since $\coarseA_{s_0}$ has its entries in $[-\tau, \tau]$, we have $\|E\| \leq \tau \sqrt{2n}$.

For releasing the initial estimates, we apply the Gaussian mechanism (\Cref{lem:gaussianmech}) to the vector $(\coarseA_{s_0} A_{s_0} + A_{s_0} \coarseA_{s_0})_{s_0}$ of $T/\ell_0$ matrices, where we index by the starts $s_0$ of the $T/\ell_0$ epochs. The $\ell_2$-sensitivity of this vector is at most $\sqrt{T/\ell_0} \cdot \|E\| \leq \sqrt{\frac{2n \tau^2 T}{\ell_0}}$, so releasing the initial estimates is
$(\frac{\eps_W}{4}, \frac{\del_W}{4})$-DP.

For the tree mechanism, as in the proof of \Cref{lem:noisy-adj}, $X_t - X_t'$ is nonzero only for $t \in \{t_1, t_2+1\}$, where it equals $\pm e_{uv}$. So, $L_t - L_t'$ is $\pm E$ at these two times, and $0$ otherwise, giving $\sum_{t \in [T]} \|L_t - L_t'\| \leq 2 \|E\| \leq 2 \tau \sqrt{2n}$, so $\treemech_L$ is
$(\frac{\eps_W}{4}, \frac{\del_W}{4})$-DP by \Cref{lem:tree-mech}.

\emph{Part (b).} Fix a block starting at $s$ in an epoch starting at $s_0$, and let $R_s := (\Lh^0 + \treemech_L(s_0, s)) - (\coarseA_{s_0} A_s + A_s \coarseA_{s_0})$, so that $\Lh_s = \clip_{\tau_L}(\coarseA_{s_0} A_s + A_s \coarseA_{s_0} + R_s)$.
Since $\treemech_L(s_0, s)$ estimates $\sum_{t = s_0 + 1}^s L_t = \coarseA_{s_0} (A_s - A_{s_0}) + (A_s - A_{s_0}) \coarseA_{s_0}$ and $\Lh^0$ estimates $\coarseA_{s_0} A_{s_0} + A_{s_0} \coarseA_{s_0}$, the matrix $R_s$ is the sum of the Gaussian noise in $\Lh^0$ which has variance
$c_{\eps_W/4,\, \del_W/4}^2 \cdot \frac{2n \tau^2 T}{\ell_0}$, and the Gaussian noise of $\treemech_L(s_0, s)$, which has variance at most
$9c_{\eps_W/4,\, \del_W/4}^2\cdot (2 \tau \sqrt{2n} \log T)^2$. Therefore, $R_s \sim \cN(0, \sigma^2 I)$, where
$\sigma^2 \leq c_{\eps_W/4,\, \del_W/4}^2 \cdot 2 n \tau^2 \left(\frac{T}{\ell_0} + 36 \log^2 T\right) = \sigma_L^2$.

Applying \Cref{lem:max-gauss} to the at most $T \binom{n}{2}$ entries of the matrices $R_s$ above the diagonal, with probability at least $0.99$, all of these entries have magnitude at most $\sigma_L \sqrt{2 \ln \big(200 T \tbinom{n}{2} \big)}$.
Note that the entries $\coarseA_{s_0} A_s + A_s \coarseA_{s_0}$ are at most $2n \tau$ in magnitude, since all entries in $A_s$ are in $\{0, 1\}$ and entries in $\coarseA_{s_0}$ are in $[-\tau, \tau]$. Therefore, with probability at least $0.99$, every entry in $(\coarseA_{s_0} A_s + A_s \coarseA_{s_0}) + R_s$ has magnitude at most $2n \tau + \sigma_L \sqrt{2 \ln \big(200 T \tbinom{n}{2}\big)} \leq \tau_L$, so nothing is clipped and $\Lh_s = \coarseA_{s_0}A_s + A_s\coarseA_{s_0} + R_s$ for all block starts $s$.
\end{proof}

\subsection{Algorithms for Short and Long Streams}
\label{sec:deferred-other-algs}

We now prove \cref{lem:baseline-tm-on-edges}, which analyzes the algorithm that outputs the triangle count of noisy adjacency matrices returned via the tree mechanism.

\begin{proof}[Proof of \cref{lem:baseline-tm-on-edges}]
Given a graph stream $\mathbf G$,
consider the algorithm that runs $\mechadj$ of \Cref{lem:noisy-adj} and outputs $\tri(\mechadj(\mathbf G[1:t]))$ for each $t \in [T]$. It is immediately event-level $(\eps, \del)$-DP by \Cref{lem:noisy-adj} and post-processing (\Cref{lem:post-proc}).

We now analyze accuracy.
By \Cref{lem:noisy-adj}\ref{item:adj-gaussian}, with probability at least $0.99$, we have $\mechadj(\mathbf G[1:t]) = A_t + Z_t$ for all $t$, where $Z_t \sim \cN(0, \sigma^2 I)$ and $\sigma = O(\cedp \log T)$.
Conditioned on this event, by
\Cref{lem:tri}\ref{item:tri-expansion}, the error at time $t$ is
\[
    \alpha_t := \tri(A_t + Z_t) - \tri(A_t) = \inn{A_t^2, Z_t} + \inn{A_t, Z_t^2} + \tri(Z_t).
\]
To understand each term, we write them out as sums:
\[
    \inn{A_t^2, Z_t}
    = \sum_{i<j \in [n]} (Z_t)_{ij} \sum_{k \neq i,j} (A_t)_{ik} (A_t)_{kj}, \qquad \inn{A_t, Z_t^2}
    = \sum_{i<j \in [n]} (A_t)_{ij} \sum_{k \neq i,j} (Z_t)_{ik} (Z_t)_{kj}.
\]
Each term is a sum over node triples: $\inn{A_t^2, Z_t}$ is a sum over triples $\{i,j,k\}$ consisting of two $A_t$-sides and one $Z_t$-side, and $\inn{A_t, Z_t^2}$ is a sum over triples consisting of one $A_t$-side and two $Z_t$-sides. Note that the entries of $Z$ are independent and mean zero, so $\E[\alpha_t] = 0$.
Moreover, the summands above (and in $\tri(Z_t)$) are uncorrelated, since they are sums of distinct sets of entries of $Z_t$.
Since the entries of $Z_t$ are independent with variance $\sigma^2$, {writing $\codeg(i,j) = (A_t^2)_{ij} \leq n$ for the number of common neighbors of $i$ and $j$ in $G_t$,} we have
\begin{align*}
    \Var(\inn{A_t^2, Z_t}) &= \sum_{i < j} \sigma^2 \codeg(i,j)^2 \leq \binom{n}{2} \cdot n^2 \cdot \sigma^2 \leq \sigma^2 n^4, \\
    \Var(\inn{A_t, Z_t^2}) &= \sum_{i < j} (A_t)_{ij}^2 \sum_{k \neq i,j} \Var(Z_{ik} Z_{kj}) \leq \binom{n}{2} \cdot n \cdot \sigma^4 \leq \sigma^4 n^3, \\
    \Var(\tri(Z_t)) &= \sum_{i<j<k} \Var(Z_{ij} Z_{ik} Z_{jk}) = \binom{n}{3} \cdot \sigma^6 \leq \sigma^6 n^3.
\end{align*}

Since the standard deviation of a sum is at most the sum of the standard deviations, we have $\sqrt{\Var(\alpha_t)} \leq \sigma n^2 + \sigma^2 n^{3/2} + \sigma^3 n^{3/2}$. Note that $\alpha_t = \inn{A_t^2, Z_t} + \inn{A_t, Z_t^2} + \tri(Z_t)$ is a polynomial of degree 3 in the independent Gaussian entries $(Z_t)_{ij}$. Therefore, applying \Cref{lem:gauss-hypercontractivity} with $\beta = \frac{1}{100T}$, for each $t \in [T]$, with probability at least $1 - \frac{1}{100T}$ we have
\[
    |\alpha_t| \leq (2 e \ln(100T))^{3/2} \left(\sigma n^2 + \sigma^2 n^{3/2} + \sigma^3 n^{3/2}\right).
\]
By a union bound over $t \in [T]$ and the event that nothing is clipped, the error at every time $t \in [T]$ is at most $|\alpha_t|$ with probability at least $1 - \frac{1}{100} - \frac{1}{100} \geq \frac{9}{10}$. Since $\sigma = O(\cedp \log T)$, we get that $|\alpha_t| = \tilde O_{\eps, \del}(n^2)$ for all $t$, showing that the algorithm is $\alpha$-accurate with $\alpha = \tilde O_{\eps, \del}(n^2)$.
\end{proof}

\end{document}